%% file: systematizing.tex
\documentclass[12pt]{article}
\usepackage[margin=1.15in]{geometry}
\usepackage{amsmath,amssymb,amsthm}
\usepackage[theme=grayscale,charsperline=72]{jlcode}
\usepackage[hidelinks]{hyperref}
\usepackage{needspace}
\DeclareMathOperator{\bin}{bin}
\newtheorem{theorem}{Theorem}
\newtheorem{lemma}{Lemma}
\begin{document}
\title{\textbf{Systematizing Permutations for Binary Hamming and
Extended Hamming Codes}}
\author{Frank R. Kschischang\\Department of
Electrical \& Computer Engineering\\University of Toronto\\
\texttt{frank@ece.utoronto.ca}}
\date{December 2, 2026; updated December 8, 2026}
\maketitle

\begin{abstract}
Parity-check matrices for binary Hamming and extended Hamming
codes with columns arranged in lexicographic order provide a
convenient mapping between syndrome and error location, but do not
generally permit systematic encoding with the information bits
occupying the first codeword positions. In this paper, we present
column permutations that enable such systematic encoding and for
which both the permutation and its inverse are easy to compute.
In particular, we construct families of permutations based on
Boolean functions and prove that they are systematizing for
Hamming codes of length $2^m-1$ and extended Hamming codes of
length $2^m$ for all $m \geq 3$.  For these constructions, both
the forward and inverse permutations admit Boolean circuits of
size $\Theta(m)$ and depth $\Theta(\log \log m)$, and can be
evaluated in software using $\mathcal{O}(\log m)$ word operations.
We also describe how to adapt these permutations to shortened
versions of the codes.
\end{abstract}

\section{Introduction}
Although binary Hamming and extended Hamming codes are among the
most familiar and extensively studied families of error-correcting
codes, the choice of an ordering of their codeword positions
presents an interesting design problem. On the one hand, arranging
the columns of a parity-check matrix in lexicographic order
provides a particularly convenient relationship between the
syndrome and the location of a single-bit error. On the other
hand, it is often desirable to have a systematic encoding in which
the information bits occupy the first codeword positions, with the
parity bits occupying the remaining positions. Such a systematic
encoding is generally incompatible with the lexicographic
ordering.  We call a column permutation that permits systematic
encoding in the desired form \emph{systematizing}. We are
particularly interested in systematizing permutations for which
both the permutation and its inverse are easy to compute.

The original motivation for studying systematizing permutations
arose in the development of fast simulation software for
higher-order staircase codes \cite{hosc25} having extended Hamming
codes as their constituent codes.  During iterative decoding, the
forward permutation is useful in syndrome computation and
updating, while the inverse permutation is used to determine error
locations from syndromes.  Since a large number of
constituent-code decoding operations are performed, the efficiency
of these operations becomes particularly important.  On modern
processors, simple arithmetic and bitwise operations can be
considerably less costly than memory accesses, making it desirable
to implement permutations algorithmically rather than by table
lookup.

A similar design problem arises in digital hardware
implementations.  Independently motivated by hardware
considerations, Bliss, Barsoum, and Feyh ~\cite{bliss} proposed a
particular ordering of the codeword positions of the $(128, 120)$
extended Hamming code in which the mapping between syndrome and
error location is accomplished by means of simple Boolean
functions. Their construction suggests a more general approach to
the design of systematizing permutations based on triangular
Boolean transformations, a special case of the T-functions studied
in cryptography~\cite{KlimovShamir2002}.  Although the triangular
structure of these transformations ensures invertibility, the
additional requirement that the permuted parity-check matrix have
a nonsingular rightmost square submatrix imposes an interesting
constraint on the choice of the Boolean functions.

Computer search results for systematizing permutations based on
affine maps over rings of integers and on Boolean functions were
reported in \cite[Sections III.B and III.C]{hosc25} for extended
Hamming codes of length up to $2^{16}$.  The present paper
develops the mathematical aspects of these constructions
considerably further. In particular, we give two families of
permutations based on Boolean functions for each of the unextended
and extended Hamming codes and prove that these permutations are
systematizing for all $m\geq3$, where $m$ denotes the number of
parity bits in the unextended code. The proofs exploit the
structure of infinite binary arrays with periodic rows, reducing
the systematizing property to the nonsingularity of their leading
principal submatrices.  We also establish that the class of
triangular Boolean permutations considered here is closed under
inversion, with the degrees of the correction monomials preserved.
Sharing intermediate results leads to asymptotically optimal
Boolean circuit size and depth, while the particular structure of
the constructions permits efficient block processing in software.
In contrast, whether systematizing affine permutations over rings
of integers exist for both code families for every $m \geq 3$
remains open.

Sections~\ref{sec:hammingcodes}--\ref{sec:systematizing} establish
notation and formulate the design problem in terms of parity-check
matrices. Three classes of systematizing permutations are then
considered: involutions (Section~\ref{sec:involutions}), affine
permutations over rings of integers (Section~\ref{sec:affine}) and
permutations defined by Boolean functions
(Section~\ref{sec:boolean}).  The main mathematical results
concern the last of these classes, for which constructions valid
for arbitrary code lengths are established. Finally,
Section~\ref{sec:shortened-codes} shows how the permutations can
be adapted to shortened versions of the corresponding codes while
retaining their desirable encoding and decoding properties.

\section{Binary Hamming and Extended Hamming Codes}
\label{sec:hammingcodes}

For $m \geq 3$, the columns of an $m \times (2^m-1)$  parity-check matrix
for any version of the $(2^m-1,2^m-1-m)$ binary Hamming code~\cite{Hamming1950,MacWilliamsSloane1977} comprise all the
nonzero binary column vectors of length $m$, taken in
arbitrary order.
Let $H_m$ be the $m \times (2^m-1)$ parity-check matrix
with columns arranged in lexicographic order.  For example,
when $m=3$, the parity-check matrix
\begin{equation}
H_3=
\left[\begin{array}{ccccccc}
0 & 0 & 0 & 1 & 1 & 1 & 1 \\
0 & 1 & 1 & 0 & 0 & 1 & 1 \\
1 & 0 & 1 & 0 & 1 & 0 & 1 
\end{array}\right]
\label{eqn:74lex}
\end{equation}
defines the $(7,4)$ Hamming code.
Using $H_m$ as a parity-check matrix
is convenient for decoding: if codeword positions
are indexed starting at 1, the syndrome
$s = eH_m^T$ corresponding to a unit-weight error pattern $e$ is
simply the binary representation of the
position in which $e$ is nonzero.  For example, in the $(7,4)$ Hamming
code, the error pattern $e=(0,0,0,0,0,1,0)$ gives the
syndrome $eH_3^T = (1,1,0)$, indicating an
error in position 6, whose
3-bit binary representation is $110$.

The Hamming code can be extended by appending an
overall parity-check bit chosen so that all extended codewords have even
Hamming weight.  A parity-check matrix for the extended code
is obtained by adjoining an additional row and column to a parity-check
matrix for the unextended code. Let
\[
E_m \triangleq \left[ \begin{array}{c|c}
0 &  \\
\vdots & H_m \\
0 & \\\hline
1 & 1 \cdots 1 \end{array} \right]
\text{ and }
F_m \triangleq \left[ \begin{array}{c|c}
1 & 1 \cdots 1 \\\hline
0 &  \\
\vdots & H_m \\
0 &  \end{array}\right];
\]
then both $E_m$ and $F_m$ are parity-check
matrices for the same $(2^m,2^m-1-m)$ extended Hamming code.
Since the columns of $H_m$ are arranged in lexicographic order,
so are the columns of $E_m$ and $F_m$.
For example,
\begin{equation}
E_3 = 
\left[\begin{array}{cccccccc}
0 & 0 & 0 & 0 & 1 & 1 & 1 & 1 \\
0 & 0 & 1 & 1 & 0 & 0 & 1 & 1 \\
0 & 1 & 0 & 1 & 0 & 1 & 0 & 1 \\
1 & 1 & 1 & 1 & 1 & 1 & 1 & 1
\end{array}\right]
\text{ and }
F_3 = 
\left[\begin{array}{cccccccc}
1 & 1 & 1 & 1 & 1 & 1 & 1 & 1 \\
0 & 0 & 0 & 0 & 1 & 1 & 1 & 1 \\
0 & 0 & 1 & 1 & 0 & 0 & 1 & 1 \\
0 & 1 & 0 & 1 & 0 & 1 & 0 & 1 
\end{array}\right]
\label{eqn:84lex}
\end{equation}
both define the same $(8,4)$ extended Hamming code.
The matrices $E_m$ and $F_m$ differ only in the placement
of the overall parity-check row.  The corresponding
syndrome bit occupies the last position for $E_m$ and
the first position for $F_m$.
Conclusions about $E_m$ apply, with obvious modifications, to $F_m$; thus,
we consider only $E_m$ in the sequel.

The
parity-check matrix $E_m$ is convenient for decoding:
every unit-weight error pattern $e$ gives a syndrome $eE_m^T$
whose last bit is 1 and whose first
$m$ bits are the binary
representation of the position in which $e$ is nonzero (with
positions now indexed starting at 0).  An error pattern
$e$ 
of even Hamming weight gives a syndrome whose last
bit is 0.  If the syndrome is nonzero, the decoder
declares a detected
but uncorrectable error pattern.

For convenience, we identify the columns of $H_m$, $E_m$, and $F_m$
with the positive integers they represent, writing, for example,
\[
H_3  = [ \begin{array}{ccccccc} 1 & 2 & 3 & 4 & 5 & 6 & 7 \end{array} ]
\text{ and }
E_3  = [ \begin{array}{cccccccc} 1 & 3 & 5 & 7 & 9 & 11 & 13 & 15 \end{array} ]
\]
for the matrices defined in (\ref{eqn:74lex}) and (\ref{eqn:84lex}).
Lexicographic ordering of the column vectors is then
equivalent to numerical ordering of their integer representations.
In this notation,
\begin{align*}
H_m & = [ \begin{array}{ccccc} 1 & 2 & 3 & \cdots & 2^m-1 \end{array} ],\\
E_m & = [ \begin{array}{ccccc} 1 & 3 & 5 & \cdots & 2^{m+1}-1 \end{array} ],\\
\text{and }
F_m & = [ \begin{array}{ccccc} 2^m & 2^m+1 & 2^m+2 & \cdots & 2^{m+1}-1 \end{array} ].
\end{align*}

For any positive integer $m$, let $J_m \triangleq \{ 0, 1, 2, \ldots, 2^m-1 \}$
and $J_m^* \triangleq J_m \setminus \{ 0 \}$.  
For $m \geq 3$,
we use $J_m^*$ and $J_m$ to index the codeword positions
of
the Hamming code of length $2^m-1$ and 
the extended Hamming code
of length $2^m$, respectively.
Thus,
for $j \in J_m^*$, the $j$th column of $H_m$ is $H_m(j) = j$.
Similarly, for $j \in J_m$, the
$j$th columns of $E_m$ and $F_m$ are
$E_m(j)=2j+1$ and $F_m(j)=2^m+j$, respectively, where
these expressions are evaluated using integer arithmetic.

\section{Co-systematic Parity-Check Matrices}
\label{sec:cosystematic}

In many applications it is convenient to
use an $(n,k)$ linear
code $C$ over a field $F$ with the property that its first (or last) $k$
codeword positions form an information set.
In the former case, $C$
admits a \emph{systematic} generator matrix
$G = [ I_k \mid P ]$, where $I_k$ is the $k \times k$ identity matrix.
An encoder that maps a message row vector $u \in F^k$ 
to the codeword $v = u G \in C$ then
produces $v = (u, uP)$, 
so the first $k$ symbols of the
codeword reproduce the message vector $u$.

The complement of an information set for a code $C$ is an
information set for its dual code 
$C^{\perp}$ \cite[Sec.~1.8]{MacWilliamsSloane1977}.
Thus the first $k$ codeword
positions form an information set for $C$ if and only if
the last $n-k$ positions form an information set for $C^{\perp}$.
The latter condition holds if and only if the last $n-k$
columns of a generator matrix for $C^{\perp}$,
i.e., of a parity-check matrix $H$ for $C$, are linearly
independent.  In other words, $C$ admits a systematic
generator matrix $G = [\, I_k \mid P \,]$ if and only if
the rightmost $(n-k)\times(n-k)$
submatrix of any $(n-k)\times n$ parity-check matrix $H$ for $C$ is
invertible.
We
call a parity-check matrix $H$ with this property \emph{co-systematic}.\footnote{Strictly speaking,
a parity-check matrix $H$ is 
in co-systematic form if and only if $H=[ -P^T \mid I_{n-k} ]$,
where $I_{n-k}$ is the $(n-k) \times (n-k)$ identity matrix. In this
paper, however, we use  \emph{co-systematic} to mean
that $H = [ Q \mid R ]$ for some nonsingular square matrix $R$,
reserving the term \emph{strict co-systematic form} for the special
case $R=I_{n-k}$.}

For example, the last three columns of
$H_3 = [\, 1~2~3~4~5~6~7 \,]$
form the square matrix
\[
[5~6~7] = \left[ \begin{array}{ccc}
1 & 1 & 1 \\
0 & 1 & 1 \\
1 & 0 & 1 \end{array}\right].
\]
Since this matrix is invertible, $H_3$ is co-systematic.

The last four columns of
$H_4$, on the other hand, form
the square matrix
\[
[12~13~14~15] = \left[ \begin{array}{cccc}
1 & 1 & 1 & 1 \\
1 & 1 & 1 & 1 \\
0 & 0 & 1 & 1 \\
0 & 1 & 0 & 1 
\end{array} \right],
\]
which is singular because it has two identical rows.
Thus $H_4$ is not co-systematic.  For $m \geq 4$,
the first two rows of the rightmost $m \times m$ submatrix
of $H_m$ are both all ones, so $H_m$ is not co-systematic.

Similarly, $E_3$ is not
co-systematic, since its last
four columns form the square matrix
\[
 [9~11~13~15] = \left[ \begin{array}{cccc}
1 & 1 & 1 & 1 \\
0 & 0 & 1 & 1 \\
0 & 1 & 0 & 1 \\
1 & 1 & 1 & 1 \end{array}\right],
\]
which is singular because its first and last rows are identical.
Indeed, $E_m$ is not co-systematic for
any $m \geq 3$, since the first and last rows of its
rightmost square submatrix are both all ones.

Thus, although $H_m$ and $E_m$ are convenient
for decoding, they are not in general co-systematic.

\section{Systematizing Permutations}
\label{sec:systematizing}

We call a permutation of the
columns of $H_m$ or $E_m$ \emph{systematizing}
if the resulting parity-check matrix
is co-systematic.
Since $E_m$ and $F_m$ differ only
by a row permutation, a systematizing
permutation for either matrix is also
systematizing for the other.

Let $\pi: J_m^* \to J_m^*$ be a permutation and
define
\[
\pi H_m 
 \triangleq [ \pi(1) ~ \pi(2) ~ \cdots ~\pi(2^m-1) ].
\]
This is a
parity-check matrix for a version of the Hamming code of length $2^{m}-1$,
with its $j$th column given by the binary representation
of $\pi(j)$.  Then $\pi$ is systematizing for $H_m$ if
$\pi H_m$ is co-systematic.
For example, the permutation $\pi:J_4^* \to J_4^*$ mapping
$j$ to $(j+8) \bmod 15$ (with the zero residue represented by 15)
is systematizing,
since $[\,9~10~11~\cdots~5~6~7~8 \,]$ is co-systematic.

Similarly,
let $\pi: J_m \to J_m$ be a permutation and
define
\[
\pi E_m \triangleq [\, 2\pi(0)+1 ~ 2\pi(1)+1 ~ \cdots ~ 2\pi(2^m-1)+1 \,]
= \left[ \begin{array}{cccc}
\pi(0) & \pi(1) & \cdots & \pi(2^m-1) \\\hline
1      &   1   &  \cdots &    1 \end{array}\right].
\]
This is a
parity-check matrix for a version of the extended Hamming code of length $2^m$,
with its $j$th column given by the binary representation of
$2 \pi (j)+1$.
Then $\pi$ is systematizing for $E_m$ if $\pi E_m$ is co-systematic.
For example,
the permutation $\pi: J_3 \to J_3$ mapping $j$
to $(j+1) \bmod 8$ is systematizing, since the resulting parity-check
matrix
$\pi E_3  = [\, 3~5~7~9~11~13~15~1 \,]$
is co-systematic.

An error pattern with a single nonzero component in position $j$ gives a syndrome
whose integer representation is $\pi(j)$ for the parity-check
matrix $\pi H_m$ and $2 \pi(j) + 1$ for
the parity-check matrix $\pi E_m$.
Thus, in
both cases, the error location can be recovered by applying the inverse
permutation to the appropriate syndrome bits.

It would be natural to identify $J_m$ with
the finite field $\mathbb{F}_{2^m}$ or the
vector space $\mathbb{F}_2^m$ and attempt to 
define systematizing permutations using invertible finite-field
or vector-space transformations.
Unfortunately, invertible linear transformations of $\mathbb{F}_{2}^m$ cannot
remedy the lack of the co-systematic property of $H_m$ for $m\geq4$, since
applying such a transformation to the column labels is equivalent to left
multiplication of $H_m$ by an invertible matrix. Similarly, applying an
invertible affine transformation to the column indices of $E_m$ is equivalent
to left multiplication of $E_m$ by an invertible matrix. Thus, except in the
case of $H_3$, systematizing permutations cannot be affine over $\mathbb{F}_2$.

One classical method for achieving a systematizing permutation
for a Hamming code is to take a cyclic version of the code.
If $\alpha \in \mathbb{F}_{2^m}$ is primitive,
then the permutation taking the integer $i \in J_m^*$ to the
finite-field element $\alpha^i$ produces the parity-check
matrix
whose $i$th column is the vector of coordinates of $\alpha^i$
with respect to some basis of $\mathbb{F}_{2^m}$ as a vector
space over $\mathbb{F}_2$.  This defines a cyclic Hamming code
of length $2^m-1$.
It is well known
that every $m$ consecutive columns of such a parity-check matrix
are linearly independent, so the matrix is co-systematic.
Unfortunately, while the forward transformation $i \mapsto \alpha^i$
can be computed by finite-field exponentiation,
the inverse transformation requires the computation
of a discrete logarithm.

In this paper we are therefore particularly
interested in systematizing permutations for which both the permutation and its
inverse are easy to compute.

\section{Systematizing Involutions}
\label{sec:involutions}

The columns of $H_m$ indexed by
$1$, $2$, $4$, $8, \ldots, 2^{m-1}$,
Hamming's original choice of check positions \cite[Sec.~3]{Hamming1950},
are the $m$ distinct unit vectors of length $m$.
Define $\pi : J_m^* \to J_m^*$ via
\[
\pi(x) \triangleq \begin{cases}
2^m - 1 - j, & \text{if } x = 2^j \text{ for } j \in \{ 0, 1, \ldots, m-1 \};\\
2^j,         & \text{if } x = 2^m-1-j \text{ for } j \in \{ 0, 1, \ldots, m-1 \};
\\
x, & \text{otherwise}.
\end{cases}
\]
This permutation
exchanges the columns containing the $m$ unit vectors with the last $m$ columns
of $H_m$, thereby producing a parity-check matrix in strict
co-systematic form.
For example,
$\pi H_4 = [15~14~3~13~5~6~7~12~9~10~11~8~4~2~1]$,
which is in strict co-systematic form, since its last four
columns form the identity matrix $I_4$.
The permutation $\pi$ is an involution, i.e., $\pi(\pi(x)) = x$ for
all $x \in J_m^*$.

Implementation of this involution requires a power-of-two test,
a range test, a count of trailing zeros, bit shifts,
and integer arithmetic operations.  For example, the following
Julia code snippet implements this involution.

{
\begin{jllisting}
# Systematizing involution for a Hamming code of length 2^m-1
# (unsafe: no checks for argument validity or overflow)
function InvolH(x, m)
    maxpos = (1 << m) - 1
    if ispow2(x)
        return maxpos - trailing_zeros(x)
    elseif (j = maxpos - x) < m
        return 1 << j
    else
        return x
    end
end
\end{jllisting}
}

Similarly, the columns of $E_m$ indexed by $0,1,2,4,\ldots,2^{m-1}$,
with integer representations
$1, 3, 5, 9, \ldots, 2^{m}+1$,
are linearly independent.
Define $\pi: J_m \to J_m$ via
\[
\pi(x) \triangleq \begin{cases}
2^m-1, & \text{if } x = 0; \\
 0,    & \text{if } x = 2^m-1; \\
2^m-2-j, & \text{ if }x = 2^j \text{ for }j \in \{ 0, 1, \ldots, m-1 \}; \\
 2^j, & \text{ if }x = 2^m-2-j \text{ for }j \in \{ 0, 1, \ldots, m-1 \}; \\
  x,  & \text{otherwise}.
\end{cases}
\]
This permutation
exchanges the $m+1$ selected columns
with the last $m+1$ columns
of $E_m$, thereby producing a co-systematic parity-check matrix.
When $m \geq 4$, the two sets of positions being exchanged
are disjoint.  When $m=3$, their only common element is $4$,
which is mapped to itself.
As before, $\pi$ is an involution.

The following Julia code snippet implements this involution.
{
\begin{jllisting}
# Systematizing involution for an extended Hamming code of length 2^m
# (unsafe: no checks for argument validity or overflow)
function InvolE(x, m)
    maxpos = (1 << m) - 1
    if iszero(x)
        return maxpos
    elseif x == maxpos
        return 0
    elseif ispow2(x)
        return maxpos - 1 - trailing_zeros(x)
    elseif (j = maxpos - 1 - x) < m
        return 1 << j
    else
        return x
    end
end
\end{jllisting}
}

For example, when $m=4$,
$[ \pi(0)~\cdots~\pi(15) ]
= [\, 15~14~13~3~12~5~6~7~11~9~10~8~4~2~1~0 \,]$.
The resulting
co-systematic parity-check matrix is
\[
\pi E_4 = [
31~29~27~7~25~11~13~15~23~19~21~17~9~5~3~1 ].
\]

An advantage of these involutions
is the simple structure of
the rightmost square submatrices of the resulting parity-check matrices. In the unextended case, this submatrix is the identity matrix $I_m$, while in
the extended case it is given by
\[
R=\left[ \begin{array}{cc}
I_m&0\\
\mathbf{1}_m&1
\end{array} \right],
\]
where $\mathbf{1}_m$ is the all-ones row vector of length $m$.
Since both submatrices are their own inverses,
systematic encoding is particularly simple in both cases.

Alternative constructions may offer advantages in software or hardware
implementations, particularly when many successive parity-check matrix columns
must be computed or when simple Boolean circuits are desired. We consider such
constructions in the following sections.

\section{Systematizing Affine Permutations in $\mathbb{Z}_n$}
\label{sec:affine}

Suppose that we identify the
index set $J_m^* = \{ 1, 2, \ldots, 2^m-1 \}$ for the codeword
positions of the Hamming code
with the ring $\mathbb{Z}_{2^m-1}$ of integers modulo $2^m-1$,
using $2^m-1$ rather than 0 to represent the additive identity.
For any integer $a$ relatively prime
to $2^m-1$ (and hence invertible in $\mathbb{Z}_{2^m-1}$)
and any integer $b$, the affine
map
\[
j \mapsto (aj + b) \bmod (2^m-1)
\]
defines a permutation $\pi$ on $J_m^*$.
The inverse permutation is also an affine transformation,
given by
$j \mapsto (a^{-1}(j-b)) \bmod (2^m-1)$,
where $a a^{-1} \equiv 1 \pmod{2^m-1}$.

If $\pi H_m(j)$ denotes the integer representation of the $j$th column
of $\pi H_m$, then $\pi H_m(j+1) = (\pi H_m(j) + a) \bmod (2^m-1)$.
This update allows successive column labels to be computed
without multiplication, which is convenient for
syndrome computation in software.

Table~\ref{tbl:affine-systematizing-hamming}
gives parameters, found by computer search, of systematizing affine
permutations for $3 \leq m \leq 16$.

Table~\ref{tbl:affine-systematizing-hamming}
also gives the \emph{rows} of $M$, the inverse of the
rightmost $m \times m$ submatrix of $\pi H_m$,
in hexadecimal notation.
For example, when $m=4$, the hexadecimal
list \texttt{[6,~5,~7,~8]} represents the matrix
\[
M = \left[ \begin{array}{cccc}
0 & 1 & 1 & 0 \\
0 & 1 & 0 & 1 \\
0 & 1 & 1 & 1 \\
1 & 0 & 0 & 0  \end{array}
\right] = 
\left[
\begin{array}{cccc}
0 & 0 & 0 & 1 \\
1 & 1 & 1 & 0 \\
0 & 1 & 1 & 0 \\
1 & 0 & 1 & 0
\end{array}\right]^{-1}.
\]
The matrix $M$ is useful for systematic encoding.
To see this, let $n=2^m-1$ and write
$\pi H_m = [ A \mid B ]$, where $A$ is an $m \times (n-m)$ matrix
and $B$ is an $m \times m$ matrix
satisfying $B^{-1} = M$.
Let $u \in \mathbb{F}_2^{n-m}$ be a message row vector.
Then $v = (u, uA^T M^T)$ is a codeword, since
\[
v (\pi H_m)^T = ( u, uA^T M^T)(\pi H_m)^T 
 = uA^T + u A^T (BM)^T
 = uA^T + uA^T
 = 0 .
\]
Thus, to determine the parity bits corresponding to the message
$u$, simply compute the partial syndrome $uA^T = (u,0)(\pi H_m)^T$ and multiply
the result by $M^T$.  Since multiplication by $M^T$ requires
inner products with the \emph{rows} of $M$, it is convenient
to tabulate these rows in hexadecimal.
Each such inner product can be computed using a bitwise \textsc{and}
followed by a computation of Hamming weight modulo two.

\begin{table}[t]
\caption{Systematizing $\mathbb{Z}_n$-Affine Permutations for
Hamming Codes, $n=2^m-1$.}
\label{tbl:affine-systematizing-hamming}
\ \\
\centerline{\begin{tabular}{|r|r|r|r|p{4in}|}\hline
$m$ & $a$ & $b$ &\rule{0pt}{2.5ex}$a^{-1}$ & rows of $M$ (hexadecimal) \\\hline
\input{hammingtab.tex}}
Note: arithmetic modulo $n$ must be implemented
to return $n$ rather than 0 as the representative of
the additive identity.  In Julia this is accomplished
using \texttt{mod1(x,n)}.
\end{table}

Similarly, suppose that we
identify the index set $J_m = \{ 0, 1, \ldots, 2^m-1 \}$
for the codeword positions of the extended Hamming code
with  the ring $\mathbb{Z}_{2^m}$ of integers modulo $2^m$.
Then for any odd integer $a$ and arbitrary integer $b$,
the affine map
\[
j \mapsto (aj + b) \bmod 2^m
\]
defines a permutation $\pi$ on $J_m$.  The inverse permutation is given by
$j \mapsto (a^{-1}(j-b)) \bmod 2^m$,
where $a a^{-1} \equiv 1 \pmod {2^m}$.  Reduction modulo $2^m$
can be implemented efficiently using a bit mask.

The integer representation of the $j$th column of $\pi E_m$
is given by
\begin{align*}
\pi E_m(j) & = 2 ((a j + b) \bmod 2^m) + 1 \\
& = (2 a j +  2 b + 1) \bmod 2^{m+1}.
\end{align*}
It follows that
\[
\pi E_m(j+1) = (\pi E_m(j)  + 2a) \bmod 2^{m+1}.
\]
This update allows successive column labels to be computed without
multiplication, which
is convenient for syndrome computation in software.

\begin{table}[t]
\caption{Systematizing $\mathbb{Z}_n$-Affine Permutations for Extended Hamming Codes, $n=2^m$.}
\label{tbl:affine-systematizing-ehamming}
\ \\
\centerline{\begin{tabular}{|r|r|r|r|p{4in}|}\hline
$m$ & $a$ & $b$ &\rule{0pt}{2.5ex}$a^{-1}$ & rows of $M$ (hexadecimal) \\\hline
\input{ehammingtab.tex}}
\end{table}

Table~\ref{tbl:affine-systematizing-ehamming} gives parameters,
found by computer search, of
systematizing affine permutations
for $3 \leq m \leq 16$.
Table~\ref{tbl:affine-systematizing-ehamming}
also gives the \emph{rows} of $M$, the inverse of the
rightmost $(m+1) \times (m+1)$ submatrix of $\pi E_m$,
in hexadecimal notation.  The systematic encoding procedure
described above applies equally to the extended case.

Tables~\ref{tbl:affine-systematizing-hamming}
and \ref{tbl:affine-systematizing-ehamming} give results
for $m \in \{ 3, 4,
\ldots, 16 \}$, which should be sufficient for most practical
applications of binary Hamming codes.  For each of
the two code families, we leave open
the question of whether systematizing $\mathbb{Z}_n$-affine
permutations exist for every $m \geq 3$.

\section{Systematizing Permutations via Boolean Functions}
\label{sec:boolean}

\subsection{Extended Hamming Codes I}
\label{subsec:ehamming1}

Suppose that we identify $J_m$ with the vector space $\mathbb{F}_2^m$,
so that an integer $i$ with binary expansion
$i = \sum_{j=0}^{m-1} b_j 2^j$ (with $b_j \in \{ 0, 1 \}$)
corresponds to the binary
vector $\bin(i) \triangleq (b_0, b_1, \ldots, b_{m-1}) \in \mathbb{F}_2^m$.

We define a permutation of vectors by specifying the bit maps
$b_0 \mapsto b_0$, $b_1 \mapsto b_1$, and, for $i \geq 2$,
$b_i \mapsto b_i + \theta_{s_i}(b_0,\ldots,b_{d-1})$,
where $\theta_s(b_0,\ldots,b_{d-1})$ represents a monomial
of degree $d \leq i$ in the variables $b_0,\ldots,b_{d-1}$ or their complements.
The parameter $s \in \{ 0, 1 \}^d$, called the monomial \emph{signature},
controls
which variables in the monomial are complemented.  In particular,
\[
\theta_s(b_0,\ldots,b_{d-1}) = \prod_{j=0}^{d-1} (s_j + b_j).
\]
For example, $\theta_{(1,0,0)}(b_0,b_1,b_2) = (1+b_0)b_1 b_2 =\overline{{b_0}} b_1 b_2$.  We will usually denote a signature $(s_0,\ldots,s_{d-1})$
by the corresponding integer $s_0 + 2 s_1 + \cdots + 2^{d-1} s_{d-1}$.
Thus $\theta_{(0,0,0)}(b_0,b_1,b_2)$ is denoted by
$\theta_0(b_0,b_1,b_2)$,
$\theta_{(1,0,0)}(b_0,b_1,b_2)$ is denoted by
$\theta_1(b_0,b_1,b_2)$, and so on.
This class of maps, a special case of
the T-functions studied in cryptography \cite{KlimovShamir2002},
was suggested by the specific example
given in \cite{bliss}.

The restriction $d \leq i$ ensures that
all such  maps are invertible.
Indeed, if $b_i \mapsto c_i = b_i + \theta_{s_i}(b_0,\ldots, b_{d-1})$,
then
\[
b_i = c_i + \theta_{s_i}(b_0,\ldots,b_{d-1}).
\]
Thus $b_i$ can be recovered from $c_i$ once
$b_0,\ldots,b_{d-1}$ have been recovered.  Since $d \leq i$,
the bits $b_0, b_1, \ldots, b_{m-1}$ can be recovered successively
in order of increasing index.  However, as the following
theorem shows, the inverse of a permutation defined by such
bit maps admits a representation of precisely the same form,
which implies that, once the
inverse signatures have been determined, all bits of
the inverse transformation can be computed directly from the input bits,
without the need for successive bit recovery.

\begin{theorem}
\label{th:inverse}
Let $\pi_m$ be a permutation on $J_m$ defined by bit maps of the form
\[
c_i=b_i+\theta_{s_i}(b_0,\ldots,b_{d_i-1}),
\]
where $1\leq d_i\leq i$, with some bits possibly left unchanged.
Then the inverse permutation is defined by bit maps of the form
\[
b_i=c_i+\theta_{t_i}(c_0,\ldots,c_{d_i-1}),
\]
with the same bits left unchanged. The degree of the monomial
associated with each modified bit is preserved under inversion and the inverse
monomial signature is given by
\[
t_i= \overline{\pi_{d_i}(\overline{s_i})} =
2^{d_i}-1-\pi_{d_i}(2^{d_i}-1-s_i),
\]
where $\pi_d$ denotes the permutation on $J_d$ induced by the
first $d$ bit maps defining $\pi_m$.
\end{theorem}

\begin{proof}
By the triangular structure of the bit maps, the first $d$
output bits depend only on the first $d$ input bits, and the resulting map
$\pi_d$ is itself a permutation. Let $\overline{s}$ denote the bitwise
complement of a signature $s$. A monomial $\theta_s$ evaluates to 1 if and only if its arguments coincide with $\overline{s}$. Thus
$\theta_{s_i}(b_0,\ldots,b_{d_i-1})=1$ if and only
if $(b_0,\ldots,b_{d_i-1})=\overline{s_i}$ 
if and only if
$(c_0,\ldots,c_{d_i-1}) =\pi_{d_i}(\overline{s_i})$.
Consequently, setting
$t_i=\overline{\pi_{d_i}(\overline{s_i})}$
gives
\[
\theta_{s_i}(b_0,\ldots,b_{d_i-1})
=\theta_{t_i}(c_0,\ldots,c_{d_i-1}).
\]
Substitution into the expression for $b_i$ gives the desired inverse bit map.
The integer expression for $t_i$ follows 
by noting that the bitwise complement of a $d_i$-bit integer $s$
is $2^{d_i}-1-s$.
\end{proof}

Since the mapping from forward to inverse signatures is a permutation
for any fixed monomial degree, identical correction monomials in the
forward transformation remain identical in the inverse transformation.

For example, for $m=5$,
\begin{align*}
\text{if } &
\renewcommand{\arraycolsep}{3pt}
\begin{array}{lllll}
c_0  = b_0, &
c_1  = b_1, &
c_2  = b_2 + \theta_{0}(b_0,b_1), &
c_3  = b_3 + \theta_{0}(b_0,b_1), &
c_4  = b_4 + \theta_{0}(b_0,b_1,b_2), 
\end{array}\\
\text{then } &
\renewcommand{\arraycolsep}{3pt}
\begin{array}{llllll}
b_0  = c_0, &
b_1  = c_1, &
b_2  = c_2 + \theta_{0}(c_0,c_1), & 
b_3  = c_3 + \theta_{0}(c_0,c_1), &
b_4  = c_4 + \theta_{4}(c_0,c_1,c_2).
\end{array}
\end{align*}
The inverse bit maps
result from Theorem~\ref{th:inverse}.
Since $\pi_2(b_0,b_1) = (b_0,b_1)$, we have
$\overline{\pi_2(\overline{(0,0)})} = (0,0)$;
this explains
the maps defining $b_2$ and $b_3$.
Similarly, $\pi_3(b_0,b_1,b_2) = (b_0,b_1,b_2+b_0 b_1)$ so
\[
\overline{\pi_3(\overline{(0,0,0)})} =
\overline{\pi_3(1,1,1)} = \overline{(1,1,0)} = (0,0,1);
\]
this explains the map defining $b_4$.

The transformation $b_i \mapsto c_i = b_i + \theta_{s_i}(b_0,\ldots,b_{d-1})$
is easy to implement in digital hardware, requiring
a single \textsc{xor} operation, a $d$-input \textsc{and} operation, and $\text{wt}(s_i)$ \textsc{not} operations,
where $\text{wt}(s)$ denotes the Hamming weight of $s$.
By Theorem~\ref{th:inverse}, the corresponding inverse bit
transformation requires the same number of \textsc{and} and \textsc{xor}
operations, although the number of \textsc{not} operations may differ.

We now define a class of bit transformations
recursively.
Let
\begin{equation}
\boxed{\begin{aligned}
c_0 & = b_0, \\
c_1 & = b_1,  \\
\text{ and, for }i \geq 2,~ c_i & = b_i + p_i, \\
\text{where }p_{2^k + s} & = \theta_s(b_0,\ldots,b_k), \quad
k \geq 1,~ 0 \leq s \leq 2^k-2, \\
p_{2^k-1} & = p_k, \quad  k \geq 2.
\end{aligned}}
\label{eqn:bitmaps}
\end{equation}
The rule defining $p_{2^k-1}$ copies the entire monomial, including
its degree and signature.

Thus, for example,
\begin{align*}
p_2 & = \theta_0(b_0,b_1) &
p_9 & =  \theta_1(b_0,b_1,b_2,b_3) \\
p_3 & = p_2 &
p_{10} & =  \theta_2(b_0,b_1,b_2,b_3) \\
p_4 & = \theta_0(b_0,b_1,b_2) &
p_{11} & =  \theta_3(b_0,b_1,b_2,b_3) \\
p_5 & = \theta_1(b_0,b_1,b_2) &
p_{12} & =  \theta_4(b_0,b_1,b_2,b_3) \\
p_6 & = \theta_2(b_0,b_1,b_2) &
p_{13} & =  \theta_5(b_0,b_1,b_2,b_3) \\
p_7 & = p_3 &
p_{14} & =  \theta_6(b_0,b_1,b_2,b_3) \\
p_8 & =  \theta_0(b_0,b_1,b_2,b_3) &
p_{15} & = p_4, \text{ etc.}
\end{align*}
The next block consists of monomials of degree 5 with signatures
$0$, $1$, \ldots, $14$ at indices $16, \ldots, 30$, followed
by $p_{31} = p_5$, which has degree 3 and signature 1.
Every monomial involves only bits of index
less than that of the bit being transformed, as required.
Indeed, for $i \geq 2$,
the monomial defining the transformation of $b_i$
involves bits of index at most $\lfloor \log_2 i \rfloor$.

Fix any $m \geq 3$ and apply these maps up to
bit index $m-1$ to define a permutation $\pi_m$ on $J_m$.
For example,
setting $m=5$ gives the
map $\pi_5$ defined by
\[
(b_0,b_1,\ldots,b_4) \mapsto
(b_0,b_1,b_2+b_0 b_1,b_3+b_0 b_1, b_4+ b_0 b_1 b_2);
\]
this is the same set of maps defining the
example following Theorem~\ref{th:inverse}.
Observe that $\pi_5$ is systematizing for
$E_5$ by noting that
$\pi_5(26) = 26$,
$\pi_5(27) = 23$,
$\pi_5(28) = 28$,
$\pi_5(29) = 29$,
$\pi_5(30) = 30$, and
$\pi_5(31) = 3$;  thus,
the last six columns of $\pi_5 E_5$ form the
matrix $[\, 53 ~ 47 ~ 57 ~ 59 ~ 61 ~ 7\,]$, which
is invertible.

In fact, $\pi_m$ is systematizing for all $E_m$, $m \geq 3$.
The initial segment
(up to $m=16$)
of the bit transformations defining $\pi_m$ was
found
by computer search,  considering the bits $b_i$ in increasing order
of index.
The possible monomials used to transform $b_i$ were considered in
lexicographic order according to their (degree, signature)
pairs, and the first
monomial yielding a systematizing permutation in conjunction
with the previous choices was selected~\cite{hosc25}.
The bit maps in (\ref{eqn:bitmaps}) 
extend the results of this computer search to all indices
$i \geq 0$, thereby providing
permutations $\pi_m$ for every $m \geq 3$.
We start with a few observations that will be useful in proving
that these permutations are systematizing.

We index the codeword positions of an extended Hamming
code using negative integers, with $-1$ representing the last position,
$-2$ the second-last position, and so on.   Assuming
a two's-complement binary representation of these integers, this numbering
is consistent with the $J_m$-based indexing used so far.
Define an infinite binary array $B$,
with rows indexed by $\{ -1, 0, 1, 2, \ldots \}$ and
columns indexed by $\{ -1, -2, -3, -4, \ldots \}$.
The topmost row of $B$, indexed by $-1$,
is all ones, and the columns of $B$ (from row $0$ onwards)
give the two's-complement
representation of the column index. (This representation
is simply the bitwise complement of the binary representation
of the column index when columns are indexed from the
left starting at zero.)   Equivalently, the columns
of $B$ are the two's-complement representations of $-1, -3, -5, \ldots$,
taken from left to right.
Thus
\begin{gather*}
\setlength{\arraycolsep}{2pt}
B=\begin{array}{ccccccccccccccccccccccccccccccccc}
1&1&1&1&1&1&1&1&1&1&1&1&1&1&1&1&1&1&1&1&1&1&1&1&1&1&1&1&1&1&1&1&\\
1&0&1&0&1&0&1&0&1&0&1&0&1&0&1&0&1&0&1&0&1&0&1&0&1&0&1&0&1&0&1&0&\\
1&1&0&0&1&1&0&0&1&1&0&0&1&1&0&0&1&1&0&0&1&1&0&0&1&1&0&0&1&1&0&0&\\
1&1&1&1&0&0&0&0&1&1&1&1&0&0&0&0&1&1&1&1&0&0&0&0&1&1&1&1&0&0&0&0&\cdots\\
1&1&1&1&1&1&1&1&0&0&0&0&0&0&0&0&1&1&1&1&1&1&1&1&0&0&0&0&0&0&0&0&\\
1&1&1&1&1&1&1&1&1&1&1&1&1&1&1&1&0&0&0&0&0&0&0&0&0&0&0&0&0&0&0&0&\\
1&1&1&1&1&1&1&1&1&1&1&1&1&1&1&1&1&1&1&1&1&1&1&1&1&1&1&1&1&1&1&1&
\end{array}.\\
\vdots
\end{gather*}
We denote 
the row indexed by $i \in  \{ -1, 0, 1, 2, \ldots \}$ by
$B_i$ and its entry in column
$j \in \{ -1, -2, -3, \ldots \}$ by $B_i(j)$.

Each row of $B$ is periodic.
Let $w^i$ denote the $i$-fold repetition $(w,w,\ldots,w)$ of
a vector $w$, and let $w^{\infty}$ denote its infinite
repetition $(w,w,w,\ldots)$.
The top row $B_{-1}$ is given by $B_{-1} = (1)^{\infty}$; then
$B_0=((1)^1,(0)^1)^\infty = (1,0)^{\infty}$,
$B_1=((1)^2,(0)^2)^{\infty} = (1,1,0,0)^{\infty}$, and so on.
For $i \geq 0$, 
$B_i = ((1)^{2^{i}},(0)^{2^{i}})^{\infty}$.   For $i \geq -1$, 
$B_i$ has fundamental period $2^{i+1}$.

For positive integers $r, c$, let $B_{r \times c}$
denote the leading $r \times c$ submatrix of $B$, given explicitly by
\[
B_{r \times c} \triangleq \left[ \begin{array}{cccc}
B_{-1}(-1) & B_{-1}(-2) & \cdots & B_{-1}(-c) \\
B_{0}(-1) & B_{0}(-2) & \cdots & B_{0}(-c) \\
 \vdots   &   \vdots  &        &  \vdots \\
B_{r-2}(-1) & B_{r-2}(-2) & \cdots & B_{r-2}(-c)
\end{array}\right].
\]
For every $m \geq 3$,
$B_{(m+1)\times 2^m}$
is a parity-check matrix for the
extended Hamming code of length $2^m$;  this submatrix
is exactly $E_m$ with its rows and columns taken in reverse order.

For $m \geq 3$, the first and the last
rows of $B_{(m+1) \times (m+1)}$ are both all ones,
so this submatrix
is singular.  Since $B_{(m+1) \times (m+1)}$ corresponds to the last
$m+1$ columns of $E_m$, this confirms our earlier observation
that $E_m$ is not co-systematic for $m \geq 3$.

%The following lemma gives precisely the number of
%trailing all-ones rows in $B_{(m+1)\times (m+1)}$.
%\begin{lemma}
%For $m \geq 3$,
%the last $m - \lceil \log_2 (m+1) \rceil $ rows
% of
%$B_{(m+1) \times (m+1)}$,
%i.e., rows indexed by $\{ \lceil \log_2 (m+1) \rceil, \ldots, m-1 \}$,
%are all-ones.
%\label{lem:allonescount}
%\end{lemma}
%\begin{proof}
%For $i \geq 0$, $B_i = ((1)^{2^{i}}(0)^{2^{i}})^{\infty}$, which
%is all-ones
%in $B_{(m+1)\times(m+1)}$ 
%if and only if $2^{i} \geq m+1$, i.e.,
%$i \geq \lceil \log_2(m+1) \rceil$.
%\end{proof}

Define a new array $C$, indexed in the same way as $B$, by
setting $C_{-1}=B_{-1}$ and transforming the remaining entries
of each column of $B$ according to (\ref{eqn:bitmaps}).
In column $j$,
$C_0(j)  = B_0(j)$,
$C_1(j)  = B_1(j)$,
$C_2(j) =  B_2(j) + \theta_0(B_0(j),B_1(j))$, and so on.
Thus
\begin{gather*}
\setlength{\arraycolsep}{2pt}
C = \begin{array}{ccccccccccccccccccccccccccccccccc}
1&1&1&1&1&1&1&1&1&1&1&1&1&1&1&1&1&1&1&1&1&1&1&1&1&1&1&1&1&1&1&1&\\
1&0&1&0&1&0&1&0&1&0&1&0&1&0&1&0&1&0&1&0&1&0&1&0&1&0&1&0&1&0&1&0&\\
1&1&0&0&1&1&0&0&1&1&0&0&1&1&0&0&1&1&0&0&1&1&0&0&1&1&0&0&1&1&0&0&\\
0&1&1&1&1&0&0&0&0&1&1&1&1&0&0&0&0&1&1&1&1&0&0&0&0&1&1&1&1&0&0&0&\cdots\\
0&1&1&1&0&1&1&1&1&0&0&0&1&0&0&0&0&1&1&1&0&1&1&1&1&0&0&0&1&0&0&0&\\
0&1&1&1&1&1&1&1&0&1&1&1&1&1&1&1&1&0&0&0&0&0&0&0&1&0&0&0&0&0&0&0&\\
1&0&1&1&1&1&1&1&1&0&1&1&1&1&1&1&1&0&1&1&1&1&1&1&1&0&1&1&1&1&1&1&
\end{array}.\\
\vdots
\end{gather*}

Write $C = B + P$, where
$P$ is an infinite array indexed in the same way as $B$ and $C$.
Since the first three rows of $C$ are identical to those of $B$,
the first three rows of $P$ are zero.
For $i \geq 2$, row $P_i$ is obtained by evaluating
the monomial $p_i$ on successive columns of $B$.
If $p_i=\theta_s(b_0,\ldots,b_{d-1})$, then $p_i$ evaluates to 1
precisely when its arguments are the bitwise complement of the signature $s$.
By the construction of $B$, it follows that $P_i=(e_{d,s})^\infty$, where
$e_{d,s}\in\mathbb F_2^{2^d}$ is the unit vector with its nonzero component in
position $s$ (with positions indexed starting at zero). Row $P_i$ therefore has
fundamental period $2^{\deg(p_i)}$, where $\deg(p_i)$ denotes the degree of
$p_i$.

For example,
\begin{align*}
e_{2,0} & = (1,0,0,0), &
e_{2,1} & = (0,1,0,0), \\
e_{3,0} & = (1,0,0,0,0,0,0,0), &
e_{3,2} & = (0,0,1,0,0,0,0,0),~\text{etc.}
\end{align*}
Thus
\begin{align*}
p_2 = p_3 = \theta_0(b_0,b_1) & \text{ gives } P_2 = P_3 = (1,0,0,0)^{\infty}\\
p_4 = \theta_0(b_0,b_1,b_2) & \text{ gives } P_4 = (1,0,0,0,0,0,0,0)^{\infty}\\
p_5 = \theta_1(b_0,b_1,b_2) & \text{ gives } P_5 = (0,1,0,0,0,0,0,0)^{\infty}\\
p_6 = \theta_2(b_0,b_1,b_2) & \text{ gives } P_6 = (0,0,1,0,0,0,0,0)^{\infty},
\text{ etc.}
\end{align*}
For $i \geq 2$, write $i = 2^k + s$, where $ 0 \leq s \leq 2^k-1$.
If $s \neq 2^k-1$, then row $P_i$ has fundamental period $2^{k+1}$;
otherwise $P_i = P_{2^k + 2^k -1 } = P_{2^{k+1}-1}$
has the same fundamental period as row $P_{k+1}$.
For $i \geq 2$, the fundamental period of $P_i$ divides
the fundamental period $2^{i+1}$ of $B_i$.   When $i < 2$, the period
of $P_i$ is equal to 1.
It follows that $C_i = B_i + P_i$ is periodic with period $2^{i+1}$
for any $i \in \{ -1, 0, 1, 2, \ldots \}$.

For every $m \geq 3$, since $\pi_m$ is by construction
a permutation on $J_m$,
the submatrix $C_{(m+1) \times 2^m}$ 
is a parity-check matrix for the
extended Hamming code of length $2^m$;  this submatrix
is exactly $\pi_m E_m$ with its rows and columns taken in reverse order.
In particular, $C_{(m+1) \times (m+1)}$, the
$(m+1)\times(m+1)$ leading principal submatrix of $C$,
corresponds to the rightmost square submatrix of $\pi_m E_m$.
The permutation $\pi_m$ is systematizing for $E_m$ if and only
if $C_{(m+1) \times (m+1)}$ is nonsingular.

\begin{lemma}
Let $M$ be a positive integer and $A$ an
invertible $M \times M$ matrix.
For $1 \leq s \leq  M$, let
$A_s$ be the submatrix of $A$ comprising the first $s$ columns of $A$.
Let $E_{s-1}$ comprise the first $s-1$ rows of the $M \times M$
identity matrix, and let $\mathbf{1}_s$ denote the
all-ones row vector of length $s$.  Then the $(M+s) \times (M+s)$ matrix
\[
D = \left[
\begin{array}{cc}
A & A_s \\
0 & \mathbf{1}_s \\
E_{s-1} & 0 
\end{array} \right]
\]
is invertible.  When $s=1$, the last block of rows is absent.
\label{lem:matrix}
\end{lemma}

\begin{proof}
Let $x=(x_1, \ldots, x_{M})$,  $y=(y_1, \ldots , y_s)$, and
suppose that $D(x,y)^T = 0$.
The first $M$ rows give $Ax^T + A_s y^T = 0$.  Multiplication 
by $A^{-1}$ yields
\[
x_r= -y_r\quad(1\leq r\leq s),\qquad x_r=0\quad (s < r \leq M).
\]
The block of rows containing $E_{s-1}$, if present,
gives $x_r=0$ for $ r \leq s-1$, and hence
$y_r=0$ for $r \leq s-1$. The middle row gives
$\sum_{r=1}^{s} y_r=0$, so $y_s=0$ and hence $x_s=0$ also.
Thus every component of $x$ and $y$ 
vanishes, so $D$ has a trivial kernel and is invertible.
The lemma holds over any field, in particular over $\mathbb{F}_2$.
\end{proof}

\begin{lemma}
Fix $k \geq 2$ and let $C'$ be the
array obtained from $C$ by swapping rows $C_k$ and $C_{2^k-1}$.  Then
$C'_{2^k \times 2^{k+1}} = [\, C_{2^k \times 2^k} \mid C_{2^k \times 2^k} \,]$.
\label{lem:rowswap}
\end{lemma}
\begin{proof}
Put $H=2^k$.
For $i \leq H-2$, consider
whether row $C_i$ repeats after $H$ columns, i.e., whether
$C_i(j-H) = C_i(j)$ for $-H \leq j \leq -1$.

First consider the array $B$.
For $i < k$, the fundamental period $2^{i+1}$ of $B_i$ divides $H$, so
$B_i$ repeats after $H$ columns.
For $ k < i \leq H-2$, the first $2H$ entries of $B_i$ are
all ones, so the first block of $H$ entries is repeated.
Row $B_k$, on the other hand, is all ones in its first $H$ positions
and all zeros in its next $H$ positions, so does not repeat.
Thus, for $i \leq H-2$,
\[
B_i(j-H) = \begin{cases}
B_i(j), & \text{ if } i \neq k, \\
1 + B_i(j), & \text{ if } i =k.
\end{cases}
\]

Next consider the array $P$. 
For $2 \leq i \leq H-2$, (\ref{eqn:bitmaps}) ensures
that $p_i$ involves only $b_0, \ldots, b_{k-1}$, i.e., $p_i$ depends
only on entries in rows $B_0, \ldots, B_{k-1}$.
The bits in these
rows repeat after $H$ columns, and since the first three all-zero
rows also repeat,
we have
$P_i(j-H) = P_i(j)$ for all $i \leq H-2$.

Since $C_i = B_i + P_i$, it follows that
\[
C_i(j-H) =  \begin{cases}
C_i(j), & \text{ if } i \neq k,\\
1 + C_i(j), & \text{ if } i = k.
\end{cases}
\]
In other words, among rows $C_i$ with $i \leq H-2$,
only $C_k$ fails to repeat.

As noted, $B_k$ is all ones in the first
$H$ columns and all zeros in the next $H$ columns.
On the other hand, since $2^k-1 > k$ when $k\geq 2$,
$B_{2^k-1}$ is all ones in its first $2H$ columns.
Since $P_{2^k-1} = P_k$ and since the fundamental period of $P_k$
divides $H$, it follows that 
$B_{2^k-1} + P_k = C_{2^k-1}$ agrees with $C_k$ in its
first $H$ entries, which are repeated in its next $H$ entries.
Swapping $C_k$ with $C_{2^k-1}$ therefore gives
$[\, C_{2^k \times 2^k} \mid C_{2^k \times 2^k} \,]$.
\end{proof}

\begin{lemma}
For any $k \geq 2$, the first $2^k$ entries of
$C_k + C_{2^k-1}$ are all zeros, and the next $2^k$ entries are all ones.
\label{lem:monomialrep}
\end{lemma}
\begin{proof}
Since $P_{2^k-1}=P_k$,
it follows that
\begin{align*}
C_k + C_{2^k-1} &= B_k + B_{2^k-1} \\
&= ((1)^{2^k},(0)^{2^k})^{\infty}
+ ((1)^{2^{2^k-1}},(0)^{2^{2^k-1}})^{\infty}  \\
&= ((0)^{2^k},(1)^{2^k}, \cdots).\qedhere
\end{align*}
\end{proof}

Fix $m \geq 4$ and write
$m = 2^k + q$ with $k \geq 2$ and $0 \leq q < 2^k$.  
For any nonnegative integer $r$, let $I_r$ denote
the $r \times r$ identity matrix (which is empty if $r=0$).
Let $Q_k$ be the $(2^k-k) \times (2^k-k)$ matrix
\[
Q_k = \left[ \begin{array}{ccc}
0 & 0           & 1 \\
0 & I_{2^k-k-2} & 0 \\
1 & 0           & 1 \end{array}\right].
\]
If $k=2$, the middle blocks of rows and columns are empty.
The matrix $Q_k$ is nonsingular, since its action is equivalent
to exchanging the first and last rows and then adding the
new first row to the new last row.
Let
\[
A_m = \left[ \begin{array}{ccc}
I_{k+1} & 0 & 0 \\
0       & Q_k &  0 \\
U_{q \times (k+1)} & 0 & I_q \end{array} \right],
\]
where
\[
U_{q \times (k+1)} = \left[ \begin{array}{cccc}
1 & 0 & \cdots & 0 \\
\vdots & 0 & \cdots & 0 \\
1 & 0 & \cdots & 0 \end{array}\right]
\]
is the $q \times (k+1)$ binary matrix whose first
column is an all-ones vector and whose remaining entries are zero.
If $q=0$, the last block of rows and the last block of columns are
absent.
The three block rows and three block columns of $A_m$
have sizes
$k+1$, $2^k-k$, and $q$.
Thus $A_m$
is an $(m+1) \times (m+1)$ matrix.
Since $A_m$ is block lower triangular with nonsingular diagonal blocks,
it is nonsingular.

\begin{lemma}
For every $m \geq 4$,
\[
A_m C_{(m+1) \times (m+1)}
= \left[ \begin{array}{cc}
C_{2^k \times 2^k} & C_{2^k \times (q+1)} \\
0 & \mathbf{1}_{q+1} \\
E_q & 0 \end{array}\right],
\]
where
$E_q$ comprises the first $q$ rows of $I_{2^k}$,
and $\mathbf{1}_{q+1}$ is the all-ones row vector of length $q+1$.
\label{lem:rowops}
\end{lemma}
\begin{proof}
Let $D = A_m C_{(m+1) \times (m+1)}$.
The rows of $C_{(m+1)\times(m+1)}$ are indexed by
$-1, 0, \ldots, m-1$.
The middle diagonal block $Q_k$ of $A_m$
acts on rows $C_{k}, C_{k+1}, \ldots, C_{2^k-1}$.
It replaces the first of these by $C_{2^k-1}$,
leaves the intervening rows unchanged, and replaces the last
by $C_{k} + C_{2^k-1}$.
The block $U_{q \times (k+1)}$, present when $q>0$,
adds $C_{-1}$ to the remaining rows $C_{2^k}, \ldots, C_{m-1}$,
thereby complementing them.

The first $2^k$ rows of $D$ are the
restrictions of $C_{-1}, C_0, \ldots, C_{2^k-2}$ to the
first $m+1$ columns, except
that $C_{k}$ is replaced by $C_{2^k-1}$.  By Lemma~\ref{lem:rowswap},
the left block is
exactly $C_{2^k \times 2^k}$ and the right block comprises its
first $q+1$ columns.

By Lemma~\ref{lem:monomialrep}, the restriction of
$C_{k} + C_{2^k-1}$ to the first $m+1$ columns gives
the next row of $D$, namely  $[\,0 \mid \mathbf{1}_{q+1}\,]$.

The final $q$ rows, if present, are indexed by
$i \in \{2^k,2^k+1,\ldots,m-1\}$.
For each such $i$, the first $m+1$ entries of $B_i$ are all ones. Adding
$C_{-1}=B_{-1}$ to $C_i=B_i+P_i$ therefore leaves the first $m+1$ entries of
$P_i$. By (\ref{eqn:bitmaps}), these rows of $P$ are the repeated
unit vectors corresponding to
the monomials $\theta_0,\theta_1,\ldots,\theta_{q-1}$ of degree $k+1$.
Since their fundamental period is $2^{k+1}\geq m+1$, each row has exactly one nonzero
entry among its first $m+1$ entries. These entries occur in the first $q$
columns, giving $[\,E_q \mid 0\,]$ as the final block of rows of $D$.
\end{proof}

\begin{theorem}
The matrix $C_{(m+1) \times (m+1)}$ is nonsingular for every $m \geq 3$. Consequently, the
recursively defined permutations obtained
from the bit maps (\ref{eqn:bitmaps}) are systematizing for $E_m$
for every  $m \geq 3$.
\label{thm:main}
\end{theorem}
\begin{proof}
We use strong induction on $m$. For $m=3$,
\[
 C_{4 \times 4}=\left[\begin{array}{cccc}
 1&1&1&1\\
 1&0&1&0\\
 1&1&0&0\\
 0&1&1&1
 \end{array}\right].
\]
The first three rows are linearly independent
and span the $(4,3)$ single-parity-check
code comprising all length-4 binary vectors of even Hamming weight.
The fourth row, having odd Hamming weight, does not belong to their span.
Since $C_{4 \times 4}$ has rank 4, it is invertible.

Now take $m \geq 4$ and write $m=2^k+q$, where $k \geq 2$ and $0\leq q<2^k$.
Since $3 \leq 2^k-1 <m $, the strong induction hypothesis ensures that
$C_{2^k \times 2^k}$ is nonsingular.  By Lemma~\ref{lem:rowops}, the matrix
$D=A_m C_{(m+1)\times(m+1)}$ has precisely the form required by
Lemma~\ref{lem:matrix} and is therefore nonsingular. Since $A_m$ is
nonsingular, so is $C_{(m+1)\times(m+1)}$.
\end{proof}

\subsection{Extended Hamming Codes II}
\label{subsec:ehamming2}

The bit maps defined in (\ref{eqn:bitmaps}) are not the only
ones that yield systematizing permutations.
Another possibility is to define
\begin{equation}
\boxed{\begin{aligned}
c_0 & = b_0,  \quad
c_1  = b_1,  \\
\text{ and, for }i \geq 2,~ c_i & = b_i + \theta_{i+1}(b_0,\ldots,b_{d_i-1}),~
\text{where }
d_i = 1 + \lfloor \log_2 (i+1) \rfloor.
\end{aligned}}
\label{eqn:bitmapstwo}
\end{equation}
Since $i+1 < 2^i$ for every $i \geq 2$, we have $d_i \leq i$, so
these bit maps again define a permutation $\pi_m$ on $J_m$ for
every $m \geq 3$.

Using the notation of Section~\ref{subsec:ehamming1}, we
redefine $C$ and $P$ so that
$C = B + P$,
where $P_{-1} = P_0 = P_1 = 0$ and,
for $i \geq 2$,
$P_i = (e_{d_i,i+1})^{\infty}$.
Thus
\begin{gather*}
\setlength{\arraycolsep}{2pt}
P = \begin{array}{ccccccccccccccccccccccccccccccccc}
0&0&0&0&0&0&0&0&0&0&0&0&0&0&0&0&0&0&0&0&0&0&0&0&0&0&0&0&0&0&0&0&\\
0&0&0&0&0&0&0&0&0&0&0&0&0&0&0&0&0&0&0&0&0&0&0&0&0&0&0&0&0&0&0&0&\\
0&0&0&0&0&0&0&0&0&0&0&0&0&0&0&0&0&0&0&0&0&0&0&0&0&0&0&0&0&0&0&0&\\
0&0&0&1&0&0&0&1&0&0&0&1&0&0&0&1&0&0&0&1&0&0&0&1&0&0&0&1&0&0&0&1&\cdots\\
0&0&0&0&1&0&0&0&0&0&0&0&1&0&0&0&0&0&0&0&1&0&0&0&0&0&0&0&1&0&0&0& \\
0&0&0&0&0&1&0&0&0&0&0&0&0&1&0&0&0&0&0&0&0&1&0&0&0&0&0&0&0&1&0&0&\\
0&0&0&0&0&0&1&0&0&0&0&0&0&0&1&0&0&0&0&0&0&0&1&0&0&0&0&0&0&0&1&0&
%0&0&0&0&0&0&0&1&0&0&0&0&0&0&0&1&0&0&0&0&0&0&0&1&0&0&0&0&0&0&0&1&\\
%0&0&0&0&0&0&0&0&1&0&0&0&0&0&0&0&0&0&0&0&0&0&0&0&1&0&0&0&0&0&0&0&
\end{array}.\\
\vdots
\end{gather*}
Note that, for every $i \geq 2$, the first $i+2$ entries
of $P_i$ are $(0,\ldots,0,1)$.

\begin{theorem}
The matrix $C_{(m+1) \times (m+1)}$ is nonsingular for every $m \geq 3$. Consequently, the permutations obtained
from the bit maps (\ref{eqn:bitmapstwo}) are systematizing for $E_m$
for every $m \geq 3$.
\end{theorem}
\begin{proof}
We use induction on $m$. For $m=3$, the matrix
\[
 C_{4 \times 4 } = \left[\begin{array}{cccc}
 1&1&1&1\\
 1&0&1&0\\
 1&1&0&0\\
 1&1&1&0
 \end{array}\right]
\]
is invertible by the same argument used to establish
the base case of Theorem~\ref{thm:main}.

For $m \geq 3$, we perform elementary row operations on
$C_{(m+2) \times (m+2)}$.
Since $m+2 \leq 2^m$ for every $m \geq 3$, the
first $m+2$ entries of $B_m$ are all ones.
Thus, using
\[
C_{-1} + C_m = B_{-1} + B_m + P_m,
\]
adding the first row to the last row of
$C_{(m+2) \times (m+2)}$ produces the row
$(0,\ldots,0,1)$.
Adding this row to each preceding row whose
last entry is nonzero produces the matrix
\[
\left[ \begin{array}{cccc}
 & & & 0 \\
\multicolumn{3}{c}{C_{(m+1)\times(m+1)}} & \vdots \\
 & & & 0 \\
0 & \cdots & 0 & 1 \end{array}\right].
\]
By the induction hypothesis, 
$C_{(m+1) \times (m+1)}$ is invertible,
so the resulting matrix is invertible.
Since elementary row operations preserve invertibility,
$C_{(m+2) \times (m+2)}$ is invertible.
\end{proof}

\subsection{Unextended Hamming Codes I}
\label{subsec:hamming1}

A construction similar
to that described in Section~\ref{subsec:ehamming1}
gives systematizing permutations for unextended
Hamming codes. Let
\begin{equation}
\boxed{\begin{aligned}
c_0&=b_0, \quad
c_1=b_1, \quad
c_2=b_2,\\
\text{and, for }i \geq 3,\qquad c_i&=b_i+q_i,\\
\text{where }\qquad q_3&=\theta_0(b_0,b_1),\\
q_4&=b_0,\\
q_{2^k+r}&=\theta_{r-1}(b_0,\ldots,b_k),
   &&k \geq 2,\quad 1\leq r \leq 2^k-1,\\
q_{2^k}&=q_k,&&k \geq 3.
\end{aligned}}
\label{eqn:hamming-bit-maps}
\end{equation}
In particular, $q_8=q_3$, $q_{16}=q_4$, and so on. As before, every
monomial involves only bits of index less than that of the bit being
transformed, so these bit maps define a permutation $\pi_m$ on $J_m$ for
every $m \geq 3$. Since no monomial has the all-ones signature,
every monomial evaluates to zero when all of its arguments are zero.
Thus $\pi_m$ fixes zero and hence restricts to
a permutation on $J_m^*$.

Let $B'$ be the infinite array obtained from $B$ by deleting the row
indexed by $-1$. Thus the rows of $B'$ are indexed by $\{0,1,2,\ldots\}$,
and its columns, as before, are indexed by $\{-1,-2,-3,\ldots\}$.
For $m \geq 3$, the submatrix $B'_{m\times(2^m-1)}$ is exactly $H_m$ with
its rows and columns taken in reverse order.

Define an array $C'$ by transforming the columns of $B'$ according to
\eqref{eqn:hamming-bit-maps} and write $C'=B'+Q$. The first three rows
of $Q$ are zero. For $i \geq 3$, row $Q_i$ is obtained by
evaluating the monomial $q_i$ on successive columns of $B'$. In the notation of Section~\ref{subsec:ehamming1},
\begin{align*}
Q_3&=(e_{2,0})^\infty,\\
Q_4&=(e_{1,0})^\infty,\\
Q_{2^k+r}&=(e_{k+1,r-1})^\infty,
  &&k \geq 2,\quad 1\leq r \leq 2^k-1,\\
Q_{2^k}&=Q_k,&&k \geq 3.
\end{align*}
For every $m \geq 3$, the submatrix $C'_{m\times(2^m-1)}$ is exactly
$\pi_m H_m$ with its rows and columns taken in reverse order. Thus
$\pi_m$ is systematizing for $H_m$ if and only if the leading principal
submatrix $C'_{m\times m}$ is nonsingular.

The following three lemmas parallel Lemmas~\ref{lem:rowswap},
\ref{lem:monomialrep}, and \ref{lem:rowops}.

\begin{lemma}\label{lem:hamming-repeat}
Fix $k \geq 3$ and let $C''$ be the array obtained from $C'$ by swapping
rows $C'_k$ and $C'_{2^k}$. Then
\[
C''_{2^k\times2^{k+1}}=
[\,C'_{2^k\times2^k}\mid C'_{2^k\times2^k}\,].
\]
\end{lemma}
\begin{proof}
Put $H=2^k$. For $0\leq i\leq H-1$, consider whether row $C'_i$
repeats after $H$ columns, i.e., whether $C'_i(j-H)=C'_i(j)$ for
$-H\leq j\leq-1$.

As in the proof of Lemma~\ref{lem:rowswap},
the rows of $B'$ indexed by $i<k$ have fundamental
periods dividing $H$, while those indexed by $i>k$ are all ones in
their first $2H$ positions. Row $B'_k$, on the other hand, is all ones
in its first $H$ positions and all zeros in its next $H$ positions.
Thus, for $0\leq i\leq H-1$,
\[
B'_i(j-H)=\begin{cases}
B'_i(j),&\text{if }i\neq k,\\
1+B'_i(j),&\text{if }i=k.
\end{cases}
\]
For $3\leq i\leq H-1$, the definition of $q_i$ ensures that it involves
only bits $b_0,\ldots,b_{k-1}$, i.e., $q_i$ depends only on entries
in rows $B_0',\ldots,B_{k-1}'$.  These rows 
repeat after $H$
columns, so $Q_i(j-H)=Q_i(j)$. The same equality holds for $i<3$,
since the corresponding rows of $Q$ are zero. Since $C'=B'+Q$, it
follows that
\[
C'_i(j-H)=\begin{cases}
C'_i(j),&\text{if }i\neq k,\\
1+C'_i(j),&\text{if }i=k.
\end{cases}
\]
In other words, among the first $H$ rows of $C'$, only $C'_k$ fails
to repeat.

Since $Q_H=Q_k$, the fundamental period of $Q_k$ divides $H$,
and the first $2H$ entries of $B_H'$ are all ones, 
row $C'_H$ agrees with $C'_k$ in its first $H$ entries,
which are repeated in its next $H$ entries. Swapping $C'_k$ and $C'_H$ therefore gives
the desired result.
\end{proof}

\begin{lemma}\label{lem:hamming-sum}
For any $k \geq 3$, the first $2^k$ entries of $C'_k+C'_{2^k}$ are all zeros,
and the next $2^k$ entries are all ones.
\end{lemma}
\begin{proof}
Since $Q_{2^k}=Q_k$, we have
$C'_k+C'_{2^k}=B'_k+B'_{2^k}$. The first $2^{k+1}$ entries of this
sum are $((0)^{2^k},(1)^{2^k})$.
\end{proof}

\begin{lemma}\label{lem:hamming-block}
Fix $m \geq 9$ and write $m=2^k+s$, where $k \geq 3$ and
$1 \leq s \leq 2^k$. If $C'_{2^k\times2^k}$ is nonsingular, then
$C'_{m\times m}$ is row-equivalent to
\[
\left[ \begin{array}{cc}
C'_{2^k\times2^k}&C'_{2^k\times s}\\
0&\mathbf{1}_s\\
E_{s-1}&0
\end{array}\right],
\]
where $E_{s-1}$ comprises the first $s-1$ rows of $I_{2^k}$ and
$\mathbf{1}_s$ is the all-ones row vector of length $s$.
\end{lemma}
\begin{proof}
Put $H=2^k$.
In $C'_{m\times m}$,
swap the rows indexed by $k$ and $H$, then
add the new row $k$ to the new row $H$.
By Lemma~\ref{lem:hamming-repeat}, the first $H$ rows of the resulting
matrix form the block $[\,C'_{H\times H}\mid C'_{H\times s}\,]$.
By Lemma~\ref{lem:hamming-sum}, the next row is
$[\,0\mid\mathbf{1}_s\,]$.

It remains to complement the final $s-1$ rows, if present. Unlike in
the extended case, there is no distinguished all-ones row. However,
since $C'_{H\times H}$ is nonsingular, there exists a row vector $u$
such that $uC'_{H\times H}=\mathbf{1}_H$. Since $C'_{H\times s}$
comprises the first $s$ columns of $C'_{H\times H}$, we also have
$uC'_{H\times s}=\mathbf{1}_s$. Thus the all-ones row vector of length $m$
is a linear combination of the first $H$ rows of the resulting matrix.
Adding this linear combination to each of the final $s-1$ rows
complements those rows.

The final $s-1$ rows, if present, are indexed by $H+r$, where $1\leq r\leq s-1$.
Since $m \leq 2H \leq 2^{H+r}$, the first $m$ entries of
$B'_{H+r}$ are all ones.
Complementing the corresponding row of the matrix therefore leaves
the first $m$ entries of
$Q_{H+r}=(e_{k+1,r-1})^\infty$.  Since the fundamental
period of $Q_{H+r}$ is $2H \geq m$,
these entries include exactly one nonzero component,
in position
$r-1$ (counting from zero).
Thus the final $s-1$ rows form the block
$[\,E_{s-1} \mid 0 \,]$, as desired.
\end{proof}

\begin{theorem}
The matrix $C'_{m\times m}$ is nonsingular for every $m \geq 3$.
Consequently, the permutations obtained from the bit maps
\eqref{eqn:hamming-bit-maps} are systematizing for $H_m$ for every
$m \geq 3$.
\end{theorem}
\begin{proof}
We use strong induction on $m$. For $3\leq m \leq 8$, the matrices
$C'_{m\times m}$ are the leading principal submatrices of
\[
C'_{8\times8}=\left[ \begin{array}{cccccccc}
1&0&1&0&1&0&1&0\\
1&1&0&0&1&1&0&0\\
1&1&1&1&0&0&0&0\\
0&1&1&1&0&1&1&1\\
0&1&0&1&0&1&0&1\\
0&1&1&1&1&1&1&1\\
1&0&1&1&1&1&1&1\\
1&1&0&1&1&1&1&1
\end{array} \right].
\]
Direct calculation shows that each of these six submatrices is
nonsingular.

Now take $m \geq 9$ and write $m=2^k+s$, where $k \geq 3$ and
$1 \leq s \leq 2^k$.  Since $3 \leq 2^k < m$, the strong induction hypothesis
ensures that
$C'_{2^k \times 2^k}$ is nonsingular. By Lemma~\ref{lem:hamming-block},
$C'_{m \times m}$ is
row-equivalent to a matrix having precisely the form required by Lemma~\ref{lem:matrix}, with
$M=2^k$ and $A=C'_{2^k \times 2^k}$. This matrix is therefore nonsingular, and
hence so is $C'_{m \times m}$.
\end{proof}

\subsection{Unextended Hamming Codes II}
\label{subsec:hamming2}

The bit maps defined in (\ref{eqn:hamming-bit-maps}) are not
the only ones that yield systematizing permutations. Another possibility, analogous to
that considered in Section~\ref{subsec:ehamming2}, is to define
\begin{equation}\label{eqn:hamming-II-bit-maps}
\boxed{\begin{aligned}
c_0&=b_0, \quad
c_1=b_1, \quad
c_2=b_2,\\
c_3&=b_3+\theta_3(b_0,b_1,b_2),\\
\text{and, for }i\geq 4,\qquad
c_i&=b_i+\theta_{i+1}(b_0,\ldots,b_{d_i-1}),
\qquad \text{where }d_i=1 + \lfloor \log_2(i+2) \rfloor.
\end{aligned}}
\end{equation}
Since $i+3 \leq 2^i$ for $i \geq 4$, we have $d_i \leq i$. Thus every monomial,
including the one used to transform $b_3$, involves only bits of index less
than that of the bit being transformed. Moreover, since $i+1 \leq 2^{d_i}-2$
for $i \geq 4$, and since the monomial used to transform $b_3$ has degree 3 and
signature 3, no monomial has the all-ones signature. As in Section~\ref{subsec:hamming1}, the bit
maps therefore define a permutation $\pi_m$ on $J_m$ that fixes zero and hence
restricts to a permutation on $J_m^*$.

Using the notation of Section~\ref{subsec:hamming1},
we redefine $C'$ and $Q$ so that
\[
C'=B'+Q,
\]
where $Q_0=Q_1=Q_2=0$, $Q_3=(e_{3,3})^\infty$, and, for $i \geq 4$,
$Q_i=(e_{d_i,i+1})^\infty$. Thus
\begin{gather*}
\setlength{\arraycolsep}{2pt}
Q = \begin{array}{ccccccccccccccccccccccccccccccccc}
0&0&0&0&0&0&0&0&0&0&0&0&0&0&0&0&0&0&0&0&0&0&0&0&0&0&0&0&0&0&0&0&\\
0&0&0&0&0&0&0&0&0&0&0&0&0&0&0&0&0&0&0&0&0&0&0&0&0&0&0&0&0&0&0&0&\\
0&0&0&0&0&0&0&0&0&0&0&0&0&0&0&0&0&0&0&0&0&0&0&0&0&0&0&0&0&0&0&0&\\
0&0&0&1&0&0&0&0&0&0&0&1&0&0&0&0&0&0&0&1&0&0&0&0&0&0&0&1&0&0&0&0&\\
0&0&0&0&0&1&0&0&0&0&0&0&0&1&0&0&0&0&0&0&0&1&0&0&0&0&0&0&0&1&0&0&\cdots\\
0&0&0&0&0&0&1&0&0&0&0&0&0&0&1&0&0&0&0&0&0&0&1&0&0&0&0&0&0&0&1&0&\\
0&0&0&0&0&0&0&1&0&0&0&0&0&0&0&0&0&0&0&0&0&0&0&1&0&0&0&0&0&0&0&0&\\
0&0&0&0&0&0&0&0&1&0&0&0&0&0&0&0&0&0&0&0&0&0&0&0&1&0&0&0&0&0&0&0&\\
0&0&0&0&0&0&0&0&0&1&0&0&0&0&0&0&0&0&0&0&0&0&0&0&0&1&0&0&0&0&0&0&
\end{array}.\\
\vdots
\end{gather*}
For $i \geq 4$, the first $i+2$ entries of $B'_i$ are all ones,
since $i+2 \leq 2^i$, while the first $i+2$ entries of $Q_i$ are
$(0,\ldots,0,1)$. Consequently, the first $i+2$ entries of $C'_i$
are $(1,\ldots,1,0)$.

As in Section~\ref{subsec:hamming1}, $C'_{m\times(2^m-1)}$ is exactly $\pi_m H_m$
with its rows and columns taken in reverse order. Thus $\pi_m$ is
systematizing for $H_m$ if and only if $C'_{m\times m}$ is nonsingular.

\needspace{8\baselineskip}
\begin{theorem}\label{thm:hamming-II}
The matrix $C'_{m\times m}$ is nonsingular for every $m \geq 3$.
Consequently, the permutations obtained from the bit maps
\eqref{eqn:hamming-II-bit-maps} are systematizing for $H_m$ for every
$m \geq 3$.
\end{theorem}

\begin{proof}
We use induction on $m$. For $m=3,4,5$, the matrices $C'_{m\times m}$ are
the leading principal submatrices of
\[
C'_{5 \times 5} = \left[ \begin{array}{ccccc}
1&0&1&0&1\\
1&1&0&0&1\\
1&1&1&1&0\\
1&1&1&0&1\\
1&1&1&1&1
\end{array}\right].
\]
The leading $3\times3$ submatrix is invertible.
In the leading $4 \times 4$ submatrix,
adding the third row
to the fourth row produces
$(0,0,0,1)$, establishing the invertibility of the submatrix.
Similarly, adding the
third row to the fifth row of $C'_{5\times 5}$ produces
$(0,0,0,0,1)$, establishing the invertibility of $C'_{5 \times 5}$.

For $m \geq 5$, we perform elementary row operations on
$C'_{(m+1)\times(m+1)}$.
 By the observation
preceding the theorem, the penultimate row (indexed by $m-1$) is
$(1,\ldots,1,0)$, and the last row (indexed by $m$) is all ones.
Adding the penultimate row to the last row produces the
row $(0,\ldots,0,1)$.
Adding this row to each
preceding row whose last entry is nonzero 
produces the matrix
\[
\left[ \begin{array}{cc}
&0\\
C'_{m\times m}&\vdots\\
&0\\
0\ \cdots\ 0&1
\end{array}\right].
\]
By the induction hypothesis, $C'_{m\times m}$ is
invertible, so the resulting matrix is invertible.
Since elementary row operations preserve invertibility,
$C'_{(m+1)\times (m+1)}$ is invertible.
\end{proof}

\subsection{Complexity of the Forward and Inverse Permutations}

We now consider the worst-case complexity of evaluating the permutations
resulting from the bit maps
(\ref{eqn:bitmaps})--(\ref{eqn:hamming-II-bit-maps}) and their inverses.
We will consider both the
Boolean circuit complexity,
which is relevant to hardware implementations,
and the number of word
operations, which is relevant to software implementations. In both cases,
sharing intermediate results allows considerable savings over the
independent evaluation of the individual bit maps.

We refer to the monomial added to any particular bit in the forward
transformations
(\ref{eqn:bitmaps})--(\ref{eqn:hamming-II-bit-maps}) and their inverses
as the \emph{correction monomial} for that bit.
An identically zero correction, corresponding to an unchanged
bit, is considered,
for the purposes of this subsection, to have degree 0.
From Theorem~\ref{th:inverse}, we know that the class of
triangular
permutations considered here is closed under inversion, and the degree
of each correction monomial is preserved.

Let $D=D(m)$ denote the maximum degree of a correction monomial.
By inspection of
(\ref{eqn:bitmaps})--(\ref{eqn:hamming-II-bit-maps}) we obtain
\[
\begin{array}{c|l}
\text{Construction}&D(m)\\ \hline
(\ref{eqn:bitmaps}) &1+\lfloor\log_2(m-1)\rfloor\\
(\ref{eqn:bitmapstwo}) &1+\lfloor\log_2 m\rfloor\\
(\ref{eqn:hamming-bit-maps})&0\ (m=3);\quad 2\ (m=4,5);\quad
1+\lfloor\log_2(m-2)\rfloor\ (m\geq6)\\
(\ref{eqn:hamming-II-bit-maps}) &0\ (m=3);\quad 1+\lfloor\log_2(m+1)\rfloor\ (m\geq4).
\end{array}
\]
In particular, $D\leq1+\lfloor\log_2(m+1)\rfloor$ and
$D=\Theta(\log m)$ for each construction.
Since the transformation of a bit $b_i$ includes
a degree one term corresponding to $b_i$ itself,
the maximum degree of the bit transformations defining
$\pi_m$, denoted by $\deg(\pi_m)$, is given as
\[
\deg(\pi_m) = \deg(\pi_m^{-1}) = \max \{ 1, D(m) \}.
\]

Consider circuits comprising two-input \textsc{and} and \textsc{xor} gates and \textsc{not} gates,
with unrestricted fan-out. Independent evaluation of the correction
monomials requires $\sum_i(d_i-1)$ \textsc{and} gates and one \textsc{xor} gate per modified
coordinate, where the sum is over the modified coordinates. At most $D$
\textsc{not} gates suffice, since complemented inputs can be shared. This gives
an $\mathcal{O}(m\log m)$ gate-count bound.

A better bound follows by sharing intermediate products. For each
$d\in\{1,\ldots,D\}$, consider the complete collection of $2^d$
monomials in the first $d$ variables or their complements. Writing
$\theta_s^{(d)}$ for a monomial of degree $d$, we have
\[
 \theta_s^{(d)}=
 \begin{cases}
 b_{d-1}\theta_s^{(d-1)},&0\leq s<2^{d-1},\\
 (1+b_{d-1})\theta_{s-2^{d-1}}^{(d-1)},&2^{d-1}\leq s<2^d.
 \end{cases}
\]
The two degree-one monomials require no \textsc{and} gates. Hence all monomials
of degrees up to $D\geq1$ can be generated using
$\sum_{d=2}^D2^d=2^{D+1}-4$ \textsc{and} gates. Including the \textsc{not} and \textsc{xor} gates,
the total gate count is at most $2^{D+1}-4+D+m$, which is $\mathcal{O}(m)$.
The same argument applies to the inverse.

To achieve small circuit depth as well as small circuit size, we can
instead generate the monomials of a given degree $d$ by dividing their
variables into two groups of sizes $\lfloor d/2\rfloor$ and
$\lceil d/2\rceil$. Generate all monomials in each group in parallel,
then form all pairwise products of the two collections. The number
$T(d)$ of \textsc{and} gates satisfies $T(1)=0$ and, for $d\geq2$,
\[
 T(d)=T(\lfloor d/2\rfloor)+T(\lceil d/2\rceil)+2^d.
\]
Induction gives $T(d)\leq 2^{d+1}$ (the cases $d=1,2,3$ may be
checked directly). The \textsc{and}-gate depth is $\lceil\log_2 d\rceil$.
Generating the collections separately for all degrees up to $D$
therefore requires $\mathcal{O}(2^D)=\mathcal{O}(m)$ gates and, including the \textsc{not} and \textsc{xor}
gates, depth at most $\lceil\log_2 D\rceil+2$ for $D \geq 1$.
The identity transformation requires no gates.

These asymptotic bounds are optimal in the stated circuit model.
Each modified coordinate is a distinct function that is not an input
coordinate, so each requires a distinct gate output. There are $m-2$
or $m-3$ modified coordinates. Moreover, a circuit of depth $h$ with
gates of fan-in at most two has degree at most $2^h$.
Thus a circuit computing either permutation has depth at least
$\lceil\log_2 D\rceil$ when $D\geq1$. We conclude that both the forward
and inverse permutations admit circuits simultaneously having size
$\Theta(m)$ and depth $\Theta(\log\log m)$, and neither asymptotic
bound can be improved in this model.

For software implementation, we assume that
an $m$-bit integer fits within a machine word and that
integer arithmetic, bitwise operations, shifts and comparisons on
such words have constant cost. Let $x$ be the integer representing
the input bits and let $M(d)=2^d-1$. A monomial can be evaluated by
means of a mask and a comparison, since
\[
 \theta_s(b_0,\ldots,b_{d-1})=1
 \quad\Longleftrightarrow\quad (x\mathbin{\&}M(d))=M(d)-s,
\]
where $\&$ denotes bitwise \textsc{and}. Thus individual bit maps can be
evaluated in constant time, giving an $\mathcal{O}(m)$ word-operation bound.

However, for a given degree $d$, precisely one of the $2^d$ possible
monomials evaluates to 1. Its signature is
\[
 s^*=M(d)-(x\mathbin{\&}M(d)).
\]
The regular blocks of bit maps in (\ref{eqn:bitmaps})--(\ref{eqn:hamming-II-bit-maps}) have consecutive signatures
and consecutive target indices. It is therefore unnecessary to evaluate
all their monomials: the single quantity $s^*$ identifies the only
possible bit to be complemented in an entire block.

More explicitly, the following table gives the regular blocks, the
candidate target index $i^*$, and the conditions for complementing
that bit. In every case the additional condition $i^*<m$ is
assumed to hold.
\[
\begin{array}{c|c|c|l}
\text{Construction}&\text{Degree}&i^*&\text{Conditions}\\ \hline
(\ref{eqn:bitmaps})&d=k+1&2^k+s^*&k\geq1,\quad s^*\leq2^k-2\\
(\ref{eqn:bitmapstwo})&d& s^*-1&i^*\geq2,\quad 2^{d-1}\leq i^*+1<2^d\\
(\ref{eqn:hamming-bit-maps})&d=k+1&2^k+s^*+1&k\geq2,\quad s^*\leq2^k-2\\
(\ref{eqn:hamming-II-bit-maps})&d&s^*-1&i^*\geq4,\quad 2^{d-1}\leq i^*+2<2^d
\end{array}
\]
If the conditions are satisfied, complement bit $i^*$ by \textsc{xor} with
$2^{i^*}$; otherwise do nothing. Each regular block thus requires only
a constant number of word operations. In (\ref{eqn:bitmaps}) and (\ref{eqn:hamming-bit-maps}), the copied
monomials at indices $2^k-1$ and $2^k$, respectively, are treated
individually. The exceptional initial maps in (\ref{eqn:hamming-bit-maps}) and (\ref{eqn:hamming-II-bit-maps}) are also treated individually.

For the forward permutation, all tests use the original input $x$,
while the complementations are applied to a separate result word $y$,
initially a copy of $x$.
The inverse permutation can be computed
in place: initialize the result word $y$ to the
permuted input and process the regular blocks and exceptional indices
in increasing order of target index. All arguments of the monomials
in a regular block precede its first target index, and hence have
already been recovered when that block is processed. The same
mask-and-comparison procedure, now applied to $y$,
therefore identifies the bit to be complemented. This gives an inverse
algorithm that does not require the inverse signatures.

The copied monomials in (\ref{eqn:bitmaps}) and (\ref{eqn:hamming-bit-maps})
can be handled without
determining their degrees or signatures. Let $x$ denote the original input word
and $y$ the partially-computed result word, in either the forward or inverse
transformation. For any previously processed coordinate, the corresponding bit
of $x\oplus y$ gives the value of its correction monomial. Thus the copying
rule $p_{2^k-1}=p_k$ in (\ref{eqn:bitmaps}) can be implemented by extracting
bit $k$ of
$x\oplus y$ and using it to complement bit $2^k-1$ of $y$, if required.
Similarly, the copying rule $q_{2^k}=q_k$ in (\ref{eqn:hamming-bit-maps})
requires only the extraction
of bit $k$ of $x\oplus y$. In both cases, the source coordinate precedes the
target coordinate and has therefore already been processed.

There are $\mathcal{O}(\log m)$ regular blocks and at most $\mathcal{O}(\log
m)$ exceptional indices, each requiring a constant number of word operations.
The regular block parameters can be generated by successive shifts.
Consequently, the worst-case number of word operations for either the forward
or the inverse permutation is $\mathcal{O}(\log m)$, with only a constant
number of words of auxiliary storage and no precomputation. This upper bound
includes the range tests and applies also to partially present final blocks.

The following 
Julia code snippet implements the systematizing permutation
defined in (\ref{eqn:bitmaps}).

{
\begin{jllisting}
# Systematizing permutation for an extended Hamming code
# of length 2^m.
# Unsafe: no checks for argument validity or overflow.
function MonomialE(x, m)
    y = x
    k = 1
    h = 2
    while h < m
        mask = 2*h - 1
        s = mask - (x & mask) # forward
        i = h + s
        if s < h - 1 && i < m
            y ⊻= 1 << i
        end
        if mask < m
            y ⊻= (((x ⊻ y) >> (k + 1)) & 1) << mask
        end
        k += 1
        h <<= 1
    end
    return y
end
\end{jllisting}}

The inverse permutation
is implemented by a nearly identical function, modifying just
the function identifier and the line marked \texttt{forward} as follows.
{
\begin{jllisting}
function InvMonomialE(x, m)
    ...
        s = mask - (y & mask) # inverse
    ...
\end{jllisting}
}
In either case, the while loop executes exactly
$\lfloor \log_2(m-1) \rfloor$ iterations.

In summary, the Boolean constructions admit linear-size,
doubly logarithmic-depth circuits in both directions. Their particular
signature structure also admits block processing in software, reducing
the worst-case number of word operations from $\mathcal{O}(m)$ for individual
bit-map evaluation to $\mathcal{O}(\log m)$. Neither approach requires a
permutation lookup table, whose direct representation would require
$\Theta(m 2^m)$ bits of storage.

\section{Systematizing Permutations for Shortened Codes}
\label{sec:shortened-codes}

Any of the systematizing permutations described in the preceding
sections can be adapted to shortened versions of the corresponding
Hamming or extended Hamming code.  To reduce the block length
by $c$, we simply shorten the code
in its first $c$ codeword positions.
Provided that $c$ is less than the dimension of the unshortened
code, these positions belong to the
information set.  Consequently,
shortening leaves the
rightmost square submatrix of the permuted
parity-check matrix unchanged.  In particular, the
parity-check matrix of the shortened code is co-systematic, and
systematic encoding uses the same matrix inverse as in the 
unshortened case.

Consider first the Hamming code of length $2^m-1$ and let
$\pi:J_m^*\to J_m^*$ be a systematizing permutation for $H_m$.
To obtain a shortened code of length $n$, where $m<n\leq 2^m-1$,
put $c=2^m-1-n$ and retain only the columns of $\pi H_m$ indexed
by $c+1,c+2,\ldots,2^m-1$.  The resulting parity-check matrix is
$  [\,\pi(c+1) ~ \pi(c+2) ~ \cdots ~\pi(2^m-1)\,] $.
This matrix defines an $(n,n-m)$ binary linear code of minimum
Hamming distance at least three.  If we index the codeword positions
of the shortened code by $c+1,c+2,\ldots,2^m-1$, the decoding
procedure is essentially unchanged.  Given a nonzero syndrome $s$
(interpreted as a positive integer), we compute $j=\pi^{-1}(s)$.
If $j>c$, we correct the bit in position $j$; otherwise, we declare
that a detected but uncorrectable error pattern has occurred, since
the syndrome does not correspond to any column of the shortened
parity-check matrix.
Thus shortening leaves $c$ nonzero
syndromes for which no single-bit correction is possible.

Similarly, let $\pi:J_m\to J_m$ be a systematizing permutation for
$E_m$.  To obtain a shortened extended Hamming code of length $n$,
where $m+1<n\leq 2^m$, put $c=2^m-n$ and retain only the columns
of $\pi E_m$ indexed by $c,c+1,\ldots,2^m-1$.  The resulting
parity-check matrix is
 $[\,2\pi(c)+1 ~ 2\pi(c+1)+1 ~\cdots ~ 2\pi(2^m-1)+1\,]$.
This matrix defines an $(n,n-m-1)$ binary linear code of minimum
Hamming distance at least four.  Index the codeword positions by
$c,c+1,\ldots,2^m-1$ and write the syndrome as $(s,p)$, where
$s$ comprises the first $m$ syndrome bits, interpreted as
an integer in $J_m$, and
$p$ is the syndrome bit corresponding to the overall parity check.
If $p=0$ and $s=0$, no error is detected.  If $p=0$ and $s \neq 0$,
the decoder declares a detected but uncorrectable error pattern.
If $p=1$, we compute
$j=\pi^{-1}(s)$, even when $s=0$.  If $j\geq c$, we correct
the bit in position $j$; otherwise, we declare that a detected
but uncorrectable error pattern has occurred.  As in the unextended
case, shortening leaves $c$ additional syndromes for which
no single-bit correction is possible.

In both cases, a zero syndrome indicates that no error has been
detected, and a syndrome corresponding to a retained column need
not have arisen from a unit-weight error pattern.  Thus the usual
possibilities of undetected errors and miscorrections remain.

If we wish to index the codeword positions of the shortened code starting at 1
in the unextended case or at 0 in the extended case, we simply use $\pi(c+j)$
in place of $\pi(j)$ when computing the column label associated with position
$j$. When decoding, we subtract $c$ from the position returned by the inverse
permutation after the range test. Apart from this offset and the range test,
the same permutation, inverse permutation, and systematic encoding procedure
can be used for all shortened versions of a given parent code.

\section{Conclusion}
We have considered three classes of systematizing permutations for binary
Hamming and extended Hamming codes. The involutions provide particularly simple
systematic encoding procedures, while the affine permutations over rings of
integers allow successive parity-check matrix columns to be computed by simple
arithmetic updates. The Boolean-function-based permutations provide
constructions valid for every $m \geq 3$. Both the forward and inverse
permutations admit Boolean circuits of
size $\Theta(m)$ and depth $\Theta(\log \log m)$ and
can be evaluated in software using $\mathcal{O}(\log m)$ word operations.
All three approaches
avoid the need for permutation lookup tables and can be adapted to shortened
codes.

Several mathematical questions remain.  In particular, the existence of
systematizing integer-affine permutations for arbitrary $m$ has yet to be
established for either code family. It would also be interesting to
characterize more generally the triangular Boolean transformations that yield
systematizing permutations and to investigate whether the associated parity
submatrices admit particularly efficient inversion or systematic encoding
procedures.

\section*{Acknowledgements}

The author thanks M. Shehadeh for useful discussions and T. A. Gulliver for
hosting him during his research leave at the University of Victoria, where much
of this paper was completed.

\end{document}

%% file: hammingtab.tex
3 & 1 & 0 & 1 & [\texttt{6}, \texttt{5}, \texttt{7}]\\
4 & 1 & 8 & 1 & [\texttt{6}, \texttt{5}, \texttt{7}, \texttt{8}]\\
5 & 3 & 1 & 21 & [\texttt{e}, \texttt{16}, \texttt{14}, \texttt{1c}, \texttt{b}]\\
6 & 5 & 3 & 38 & [\texttt{7}, \texttt{37}, \texttt{28}, \texttt{b}, \texttt{33}, \texttt{1d}]\\
7 & 3 & 64 & 85 & [\texttt{30}, \texttt{b}, \texttt{3e}, \texttt{1d}, \texttt{2f}, \texttt{17}, \texttt{40}]\\
8 & 7 & 130 & 73 & [\texttt{d3}, \texttt{da}, \texttt{69}, \texttt{a6}, \texttt{f6}, \texttt{3d}, \texttt{4d}, \texttt{80}]\\
9 & 9 & 258 & 284 & [\texttt{c0}, \texttt{cd}, \texttt{34}, \texttt{13f}, \texttt{166}, \texttt{69}, \texttt{113}, \texttt{19a}, \texttt{100}]\\
10 & 19 & 512 & 700 & [\texttt{67}, \texttt{a2}, \texttt{145}, \texttt{91}, \texttt{18b}, \texttt{5a}, \texttt{be}, \texttt{168}, \texttt{16}, \texttt{200}]\\
11 & 27 & 1024 & 834 & [\texttt{300}, \texttt{356}, \texttt{362}, \texttt{315}, \texttt{18a}, \texttt{2b}, \texttt{2b1}, \texttt{c5}, \texttt{158}, \texttt{ac}, \texttt{400}]\\
12 & 53 & 2048 & 2627 & [\texttt{1c8}, \texttt{7c8}, \texttt{105}, \texttt{1e1}, \texttt{4f}, \texttt{6ea}, \texttt{341}, \texttt{7ba}, \texttt{3de}, \texttt{378}, \texttt{1c}, \texttt{800}]\\
13 & 89 & 4096 & 5430 & [\texttt{c00}, \texttt{37}, \texttt{c1b}, \texttt{825}, \texttt{176}, \texttt{e47}, \texttt{138}, \texttt{60d}, \texttt{798}, \texttt{c9c}, \texttt{fcc}, \texttt{cc5}, \texttt{1000}]\\
14 & 163 & 8199 & 10855 & [\texttt{1800}, \texttt{26e}, \texttt{1648}, \texttt{f8}, \texttt{de6}, \texttt{3109}, \texttt{3c31}, \texttt{3e}, \texttt{503}, \texttt{3e3}, \texttt{3aff}, \texttt{1043}, \texttt{3062}, \texttt{2000}]\\
15 & 303 & 16390 & 16762 & [\texttt{3000}, \texttt{6065}, \texttt{2168}, \texttt{47}, \texttt{715b}, \texttt{2709}, \texttt{2b59}, \texttt{1441}, \texttt{480c}, \texttt{18a1}, \texttt{35e7}, \texttt{6bd3}, \texttt{1680}, \texttt{2019}, \texttt{4000}]\\
16 & 553 & 32768 & 36382 & [\texttt{6000}, \texttt{602}, \texttt{2403}, \texttt{17b9}, \texttt{821}, \texttt{11a1}, \texttt{c31}, \texttt{7009}, \texttt{3301}, \texttt{4e6d}, \texttt{f60}, \texttt{fb4}, \texttt{7326}, \texttt{71cb}, \texttt{f55}, \texttt{8000}]\\\hline\end{tabular}

%% file: ehammingtab.tex
3 & 1 & 1 & 1 & [\texttt{c}, \texttt{a}, \texttt{e}, \texttt{9}]\\
4 & 3 & 0 & 11 & [\texttt{16}, \texttt{1c}, \texttt{1b}, \texttt{1f}, \texttt{f}]\\
5 & 3 & 0 & 11 & [\texttt{21}, \texttt{16}, \texttt{3d}, \texttt{3a}, \texttt{1f}, \texttt{2e}]\\
6 & 3 & 3 & 43 & [\texttt{60}, \texttt{16}, \texttt{7c}, \texttt{3a}, \texttt{5e}, \texttt{2e}, \texttt{41}]\\
7 & 5 & 5 & 77 & [\texttt{c0}, \texttt{1c}, \texttt{56}, \texttt{ea}, \texttt{ae}, \texttt{74}, \texttt{3a}, \texttt{81}]\\
8 & 9 & 11 & 57 & [\texttt{180}, \texttt{19a}, \texttt{68}, \texttt{17f}, \texttt{1cd}, \texttt{d2}, \texttt{127}, \texttt{35}, \texttt{101}]\\
9 & 19 & 19 & 27 & [\texttt{ce}, \texttt{144}, \texttt{28a}, \texttt{122}, \texttt{316}, \texttt{b4}, \texttt{17c}, \texttt{2d0}, \texttt{2c}, \texttt{201}]\\
10 & 27 & 27 & 531 & [\texttt{600}, \texttt{6ac}, \texttt{6c4}, \texttt{62a}, \texttt{314}, \texttt{56}, \texttt{562}, \texttt{18a}, \texttt{2b0}, \texttt{158}, \texttt{401}]\\
11 & 53 & 53 & 541 & [\texttt{390}, \texttt{f90}, \texttt{20a}, \texttt{3c2}, \texttt{9e}, \texttt{dd4}, \texttt{682}, \texttt{f74}, \texttt{7bc}, \texttt{6f0}, \texttt{38}, \texttt{801}]\\
12 & 89 & 89 & 2025 & [\texttt{1800}, \texttt{6e}, \texttt{1836}, \texttt{104a}, \texttt{2ec}, \texttt{1c8e}, \texttt{270}, \texttt{c1a}, \texttt{f30}, \texttt{1938}, \texttt{1f98}, \texttt{198a}, \texttt{1001}]\\
13 & 163 & 170 & 4875 & [\texttt{3000}, \texttt{4dc}, \texttt{2c90}, \texttt{1f0}, \texttt{1bcc}, \texttt{213}, \texttt{1863}, \texttt{7c}, \texttt{a06}, \texttt{7c6}, \texttt{15ff}, \texttt{2086}, \texttt{c5}, \texttt{2001}]\\
14 & 301 & 308 & 13989 & [\texttt{6000}, \texttt{3cd5}, \texttt{7a}, \texttt{230}, \texttt{2ba3}, \texttt{30a0}, \texttt{5fa6}, \texttt{2a3a}, \texttt{2eac}, \texttt{cc3}, \texttt{54f0}, \texttt{6320}, \texttt{2e20}, \texttt{4b9f}, \texttt{4001}]\\
15 & 553 & 553 & 14873 & [\texttt{c000}, \texttt{c04}, \texttt{4806}, \texttt{2f72}, \texttt{1042}, \texttt{2342}, \texttt{1862}, \texttt{e012}, \texttt{6602}, \texttt{9cda}, \texttt{1ec0}, \texttt{1f68}, \texttt{e64c}, \texttt{e396}, \texttt{1eaa}, \texttt{8001}]\\
16 & 1065 & 1155 & 55321 & [\texttt{18000}, \texttt{18c02}, \texttt{4a}, \texttt{fde2}, \texttt{1986b}, \texttt{161d0}, \texttt{1569a}, \texttt{1588b}, \texttt{c600}, \texttt{cc19}, \texttt{166d8}, \texttt{9d66}, \texttt{fe66}, \texttt{101c3}, \texttt{11007}, \texttt{1805}, \texttt{10001}]\\\hline\end{tabular}

%% file: systematizing.bbl
\begin{thebibliography}{9}
\bibitem{hosc25}
M. Shehadeh, F. R. Kschischang, A. Y. Sukmadji, and W. Kingsford,
``Higher-order staircase codes,'' \emph{IEEE Trans.\ Inf.\ Theory},
vol.~71, no.~4, pp.~2517--2538, Apr.\ 2025.
\bibitem{bliss}
W. Bliss, M. F. Barsoum, and G. Feyh,
``Proposal for a specific (128,~120) extended inner Hamming code
with lower power and lower latency soft Chase decoding than textbook
codes,'' slide presentation for the IEEE 802.3df Task Force,
Sep.~23, 2022.
Available:
\url{https://www.ieee802.org/3/df/public/22_10/22_1005/bliss_3df_01_220929.pdf}.
\bibitem{KlimovShamir2002}
A. Klimov and A. Shamir, ``A new class of invertible mappings,''
in \emph{Cryptographic Hardware and Embedded Systems---CHES 2002},
Lecture Notes in Computer Science, vol.~2523, Springer, 2003, pp.~470--483.
\bibitem{Hamming1950}
R.~W.~Hamming, ``Error detecting and error correcting codes,''
\emph{Bell Syst.\ Tech.\ J.}, vol.~29, no.~2, pp.~147--160, Apr.~1950.
\bibitem{MacWilliamsSloane1977}
F.~J.~MacWilliams and N.~J.~A.~Sloane, \emph{The Theory of
Error-Correcting Codes}.  Amsterdam: North-Holland, 1977.
\end{thebibliography}
